\documentclass[aps,prl,twocolumn,superscriptaddress,showpacs,amsmath,amstex,amssymb,citeautoscript]{revtex4-1}

\usepackage[T1]{fontenc}
\usepackage[utf8]{inputenc}
\usepackage{lipsum}
\usepackage{caption}
\usepackage{amsmath}
\usepackage{amssymb}
\usepackage{ragged2e}
\usepackage{bbm}
\usepackage{braket}
\usepackage{xcolor}
\usepackage{pifont}

\usepackage[mathscr]{euscript}
\usepackage[shortlabels]{enumitem}
\usepackage[justification=justified]{subcaption}
\usepackage{graphicx}
\usepackage{lipsum}
\allowdisplaybreaks
\usepackage{float}
\usepackage{graphicx}
\usepackage{dsfont}
\usepackage{comment}
\usepackage[colorlinks=true]{hyperref}
\hypersetup{
    bookmarks=true,         
    unicode=false,          
    pdftoolbar=true,        
    pdfmenubar=true,        
    pdffitwindow=false,     
    pdfstartview={FitH},   
    pdftitle={TITLE},    
    pdfauthor={Someone et al.},    
    pdfsubject={},   
    pdfcreator={},   
    pdfproducer={}, 
    pdfkeywords={} {} {}, 
    pdfnewwindow=true,      
    colorlinks=true,       
    linkcolor=blue, 
    citecolor=blue,        
    filecolor=magenta,     
    urlcolor=blue           
}

\newcommand{\equref}[1]{Eq.~(\ref{#1})}

\renewcommand{\vec}[1]{\boldsymbol{#1}}
\definecolor{wrongultramarine}{rgb}{1,0.5,0}
\newcommand{\change}[1]{}

\definecolor{oldcol}{rgb}{0.70,0.00,0.45}
\definecolor{newcol}{rgb}{0.00,0.45,0.25}
\definecolor{cmtcol}{rgb}{0.85,0.42,0.00}

\begin{document}

\title{Topological magnetization and the energetics of spin skyrmions in moiré Chern bands
}

\affiliation{Max Planck Institute for Solid State Research, D-70569 Stuttgart, Germany}
\affiliation{School of Natural Sciences, Technische Universit\"at M\"unchen, D-85748 Garching, Germany}

\author{Jeyong Park}
\affiliation{Max Planck Institute for Solid State Research, D-70569 Stuttgart, Germany}
\affiliation{School of Natural Sciences, Technische Universit\"at M\"unchen, D-85748 Garching, Germany}
\author{Achim Rosch}
\affiliation{Institute for Theoretical Physics, University of Cologne, 50937 Cologne, Germany}

\begin{abstract}
Charge can be added to a ferromagnetic Chern insulator either by doping
the Chern bands directly or by forming skyrmionic spin textures.
For small doping, the energies $E_\pm = 4\pi\rho_s \mp \mathcal{M}_T$
of large skyrmions and antiskyrmions are governed by the spin
stiffness $\rho_s$ and a second contribution, which is odd in
the winding number with a coefficient $\mathcal{M}_T$ we call
\textit{topological magnetization}.
It is related to, but distinct from, the orbital magnetization
of the Chern bands.
We develop efficient methods to compute both quantities within a
Hartree-Fock calculation.
As a concrete example, we study twisted monolayer-bilayer graphene
in a displacement field, where a quantum anomalous Hall state
with Chern number $|C|=2$ has recently been reported, and thus skyrmions carry charge $\pm 2e$.
Remarkably, we find that $\mathcal{M}_T$ is comparable to
$4\pi\rho_s$ making skyrmionic excitations cheaper than
conventional quasiparticles over wide regions of the phase diagram,
but only for one sign of doping.
\end{abstract}

\maketitle

\textit{Introduction.}---
Skyrmions are topological textures whose quantum numbers need not resemble
those of the microscopic fields from which they are built; in Skyrme's
original proposal, baryon number is identified with the winding number of a
pion field~\cite{Skyrme1961,Skyrme1962}. A particularly clean solid-state
realization occurs in quantum Hall ferromagnets. A magnetic skyrmion imprints
a Berry phase onto the electronic wavefunction, which acts as an emergent
magnetic field, carrying $\pm1$ emergent flux quantum for the winding number
$W=\pm1$. In a quantum Hall system at filling $\nu$, i.e.\ with $\nu$
electrons per flux quantum, a skyrmion therefore carries the electric charge
$\pm\nu e$: a fermionic excitation for $\nu=1$, and a charge-$2e$ boson for
$\nu=2$. This physics was established in the seminal work of Sondhi,
Karlhede, Kivelson, and Rezayi~\cite{Sondhi1993} and subsequently confirmed by
NMR measurements of the spin polarization near $\nu=1$ in GaAs quantum
wells~\cite{Barrett1995}. The mechanism to stabilize topological textures differs fundamentally from conventional magnets,
where one typically requires chiral spin-orbit
interactions or magnetic frustration~\cite{muehlbauer09,Nagaosa2013}. In quantum Hall ferromagnets, neither is necessary, as
skyrmions carry electric charge and can therefore become energetically
favorable upon doping, provided that the energy of their formation is lower than that of
conventional charged quasiparticles.

Moir\'e materials have established themselves as a versatile platform for
interaction-driven topological bands: integer quantum anomalous Hall (QAH) states
have been observed in several graphene-based
moir\'e systems~\cite{Sharpe2019,Serlin2020,Chen2020,waters2025chern,xie2025tunable}, and fractional ones have been
reported more
recently~\cite{Cai2023,Zeng2023,Park2023,lu2024fractional,lu2025extended}.
This opens new settings for the physics of skyrmion textures. In conventional quantum Hall ferromagnets, the external
magnetic field both generates topologically nontrivial
Landau levels and produces a Zeeman coupling that
penalizes non-collinear spin configurations.
In moir\'e Chern insulators with the Chern number $C$, by contrast, nontrivial
band topology exists already in the absence of 
magnetic fields, and spontaneous valley polarization
determines the sign of $C$.
Spin polarization arises independently from exchange
interactions and, in the absence of spin-orbit coupling (SOC),
spontaneously breaks an exact $SU(2)$ spin-rotation symmetry.
A filled Chern band carries a sizable orbital magnetization
\cite{Xiao2005,NiuReview2010}, which couples the valley order to 
external magnetic fields and allows the sign of $C$ to be reversed by small
fields or by current pulses in a hysteresis loop~\cite{polshyn2020electrical}. We will argue below that this orbital
magnetization also provides a contribution to the energetics of topological
textures.

In a Chern ferromagnet, the winding number $W$ of such a texture is tied to its
electric charge, $Q=WC$~\cite{Sondhi1993,NiuReview2010, Freimuth2013}. In systems without SOC, it was argued that weak doping of the QAH state favors
large spin textures, and that the interplay of long-range Coulomb interactions
and spin stiffness selects tetarton lattices -- smooth, periodic textures with
vanishing net magnetization and $W=\pm2$ per magnetic unit cell
-- rather than simple skyrmion
lattices~\cite{Bomerich2020,kwan2022skyrmions}. Related works have explored
skyrmionic charge transport, skyrmion pairing, spin polarons, and skyrmion
crystallization in Chern
ferromagnets~\cite{guan2023unconventional,yu2023spin,may2026skyrmion,tan2025ideal,gao2026microscopic,Chatterjee2020,Khalaf2021,KhalafVishwanath2022}.
For $|C|=2$, where skyrmions carry charge $2e$ and obey bosonic statistics, this
physics connects naturally to proposals for superconductivity arising from the
condensation of charged topological textures~\cite{zhang2019nearly}.

The energetics of smooth textures is usually primarily discussed in terms of the spin
stiffness $\rho_s$. Here, we show that a second term of the same order in
the gradient expansion, linear in $W$ and fixed by a quantity which
we call the \textit{topological magnetization} $\mathcal{M}_T$, is equally decisive.
Together with $\rho_s$ and the band-gap, $\mathcal{M}_T$ determines whether, and for which
sign of the doping, topological textures emerge. $\mathcal{M}_T$
is related to the orbital magnetization of the Chern band, but not identical
to it.

As a concrete example, we study twisted monolayer-bilayer graphene (TMBG), a
monolayer of graphene stacked on Bernal bilayer graphene with a small relative
twist angle. A perpendicular displacement field, parameterized by the
interlayer potential difference $U$, tunes the band
topology~\cite{park2020gate,park2026tuning,rademaker2020topological,wang2025chern}: the
isolated, spin- and valley-resolved conduction band acquires 
$C=\pm2 \ (C=\mp1)$ for $U>0 \ (U<0)$, with the sign set by which valley is
polarized. QAH states with $|C|=2$ at filling $\nu=1,3$ have been
reported
experimentally~\cite{qin2026engineering,xu2021tunable,polshyn2020electrical,polshyn2022topological,chen2021electrically,li2022imaging}.

\vspace{1em}
\textit{Energetics of skyrmions.}---
In a two-dimensional ferromagnet without SOC, the energy of a smooth magnetic texture can be expressed in terms of the local orientation $\vec n$ of the spin polarization \cite{NoteConvention}. As it is spin-rotation invariant, there are only two terms to leading order in the gradients
\begin{align}
E = \int d^2\vec{r}\,
\left[
\frac{1}{2}\rho_s (\nabla \vec n)^2
-\frac{\mathcal M_T}{4 \pi}\,\vec n\cdot
\left(\partial_x\vec n\times\partial_y\vec n\right)
\right],\label{eq:e}
\end{align}
with spin stiffness $\rho_s$. 
Emphasizing the significance and origin of the prefactor $\mathcal M_T$ is a central goal of our paper. We call $\mathcal M_T$ the topological magnetization,
since the topological charge density is proportional
to the emergent magnetic field, see below.
 $\mathcal M_T$ is odd under time-reversal and therefore vanishes in ferromagnets in which time-reversal symmetry (TRS) is broken only by magnetism. This is, however, different in systems where TRS is broken by other degrees of freedom, typically orbital or valley order, as in our moiré Chern systems.

The second term of Eq.~(\ref{eq:e}) is topological and evaluates to $-\mathcal M_T W$, where
\begin{align}
W=\frac{1}{4\pi}\int d^2\vec{r}\,
\vec n\cdot
\left(\partial_x\vec n\times\partial_y\vec n\right)
\in \mathbb Z
\end{align}
is the integer-valued skyrmion winding number. The first term of Eq.~(\ref{eq:e}) is minimized by the Belavin-Polyakov solution~\cite{BelavinPolyakov1975}, with energy $4\pi \rho_s |W|$. Thus, the energy for a single skyrmion or antiskyrmion is \cite{NoteConvention}
\begin{align}
E_{\pm}=4\pi \rho_s\mp \mathcal M_T \label{skyrenerg}.
\end{align}
This formula applies in the limit of a small density of topological defects. Corrections arise from higher-order gradient terms and from long-range Coulomb interaction \cite{SM}; they determine which type of texture is favored. For example, Coulomb interactions stabilize the so-called tetarton lattices instead of ordinary skyrmion lattices \cite{Bomerich2020,kwan2022skyrmions}.

To see where $\mathcal{M}_T$ originates, we consider how the magnetic textures affect non-interacting Chern bands. We perform a local rotation of a spin ferromagnet aligned along $z$ axis,
which trades the texture for a $SU(2)$ gauge field (see End Matter)
\begin{align}
\boldsymbol{\mathcal{A}}_i=-i\mathcal{U}^\dagger\partial_i \mathcal{U}
 =\frac{1}{2}\sum_{a\in\{x,y,z\}}\mathcal{A}^a_is_a, \ \ \mathcal{U}\in SU(2)\label{Eq.SU2},
\end{align}
with Pauli matrices $s_a$ in spin space. In the adiabatic approximation, only the diagonal component
$\mathcal{A}^z_i$ is retained, which describes the $U(1)$ Berry phase of electrons with a spin adiabatically following $\vec n$. This term acts exactly as if the Chern bands experience a magnetic field~\cite{dong2024chiral}
\begin{align}
B_{\rm em}=\frac{\Phi_0}{4\pi}\,
  \vec{n}\cdot(\partial_x\vec{n}\times\partial_y\vec{n}),
\end{align}
with $\Phi_0=h/e$, so that a skyrmion carries exactly one emergent flux
quantum. In a system with (orbital) magnetization, one obtains a contribution to the energy linear in $B_{\rm em}$ as
$\delta E=-\int d^2\vec{r}\,M_{\rm orb}B_{\rm em}$. Thus, the contribution to the energy, $\delta E=-\mathcal M_\text{OM} W$, from  $\mathcal A^z$ gives~\cite{dong2024chiral}
\begin{align}\mathcal{M}_\text{OM}=\Phi_0 M_{\rm orb} \label{OMenergy},
\end{align}
with the
 orbital magnetization of the occupied bands $M_{\rm orb}$, weighted by their spin orientation \cite{Xiao2005,Thonhauser2005,Ceresoli2006,NiuReview2010}.

\begin{figure}[t]
	\centering
	\includegraphics[width= \linewidth]{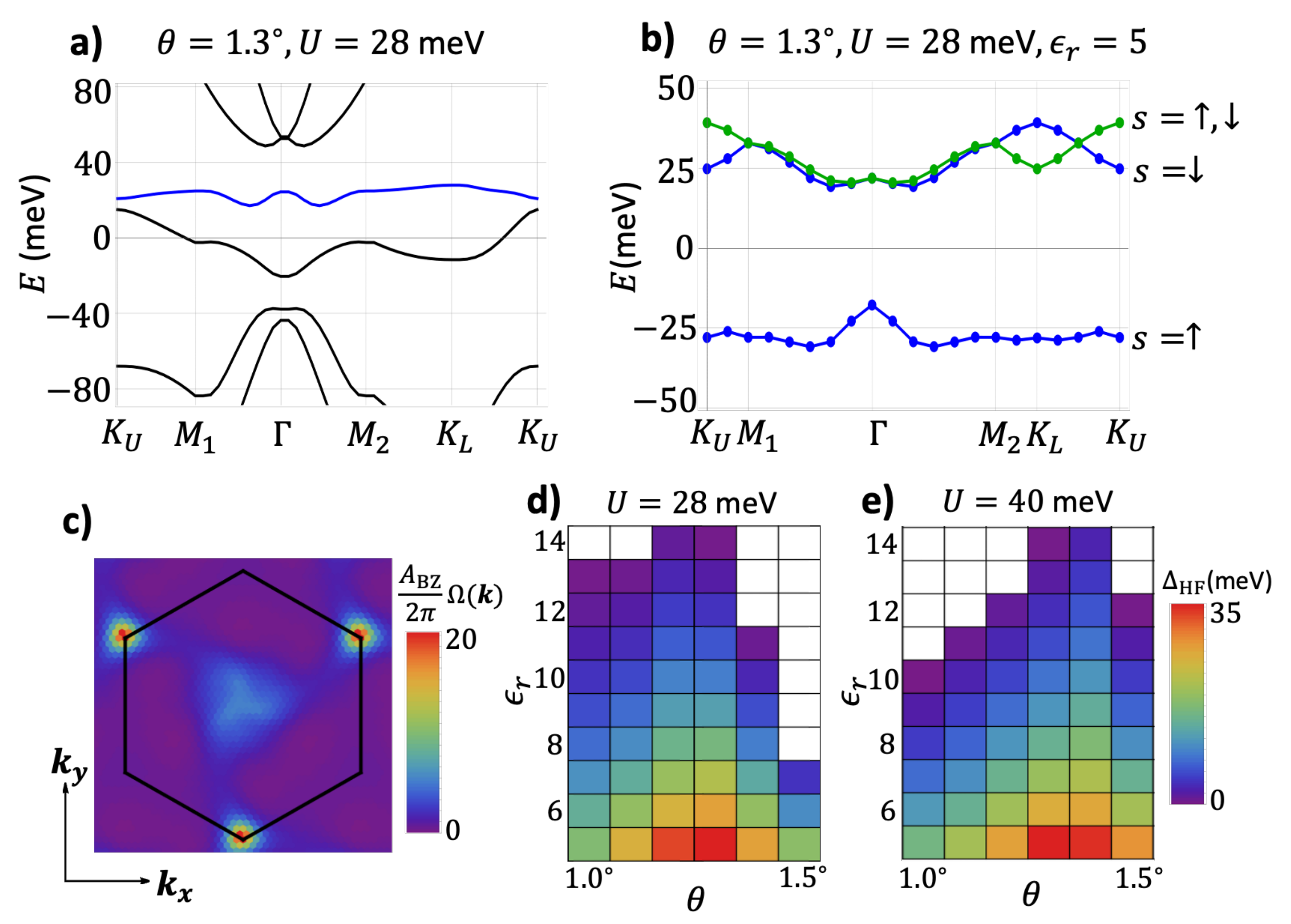}
	\caption{{\bf Band structure of TMBG}
\justifying (\textbf{a}) Valley-resolved single-particle band structure of TMBG. QAH state is obtained by filling electrons to a single flavor of the blue band with $|C|=2$.
(\textbf{b}) HF band structure of spin-valley ferromagnetic Chern insulator at filling $\nu=1$ from TMBG. The blue (green) bands describe the  valley $K$($K'$) sector, having $C=2 \ (C=-2)$. The spin sector of each band is shown next to the figure. Note that $E^{\text{HF}}_{\vec{k},K', \uparrow}= E^{\text{HF}}_{\vec{k},K', \downarrow}= E^{\text{HF}}_{-\vec{k},K ,\downarrow}$ in our model [see Eq.~\eqref{singleparticle} for the notation, but replaced with HF dispersion], which neglects small inter-valley corrections. 
(\textbf{c}) Berry curvature distribution $\frac{A_{\text{BZ}}}{2\pi}\Omega(\vec{k})$ for $(\uparrow,K)$-HF band in (\textbf{b}). (\textbf{d}) HF band-gap $\Delta_{\text{HF}}$ for $U=28 \ \text{meV}$ and (\textbf{e}) $U=40 \ \text{meV}$ as a function of twist angle $\theta$ and relative permittivity $\epsilon_r$ at $\nu=1$. We discarded the range of $(\theta,\epsilon_r)$, where the HF ground state is gapless. The system size is $12\times12$.}  \label{FigSPTMBG}
\end{figure}

\begin{figure}[t]
	\centering
	\includegraphics[width= \linewidth]
{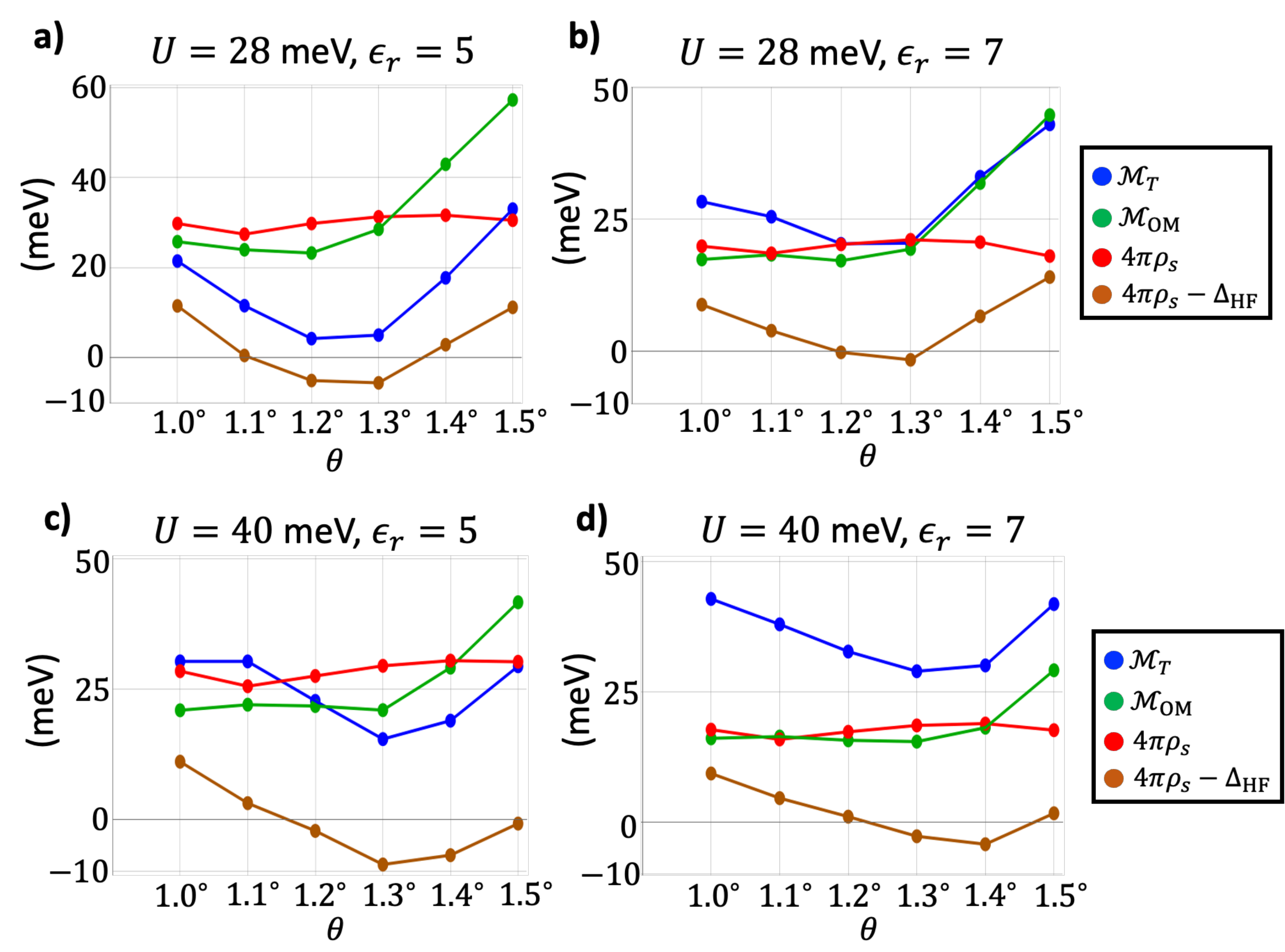}
	\caption{\textbf {Energetics of topological textures in TMBG with  $C=2$ Chern bands.} 
     Topological magnetization $\mathcal {M}_T$, $\mathcal {M}_{\text{OM}}$ [see Eq.~\eqref{OMenergy}], $4\pi\rho_s$ and $4\pi\rho_s-\Delta_{\text{HF}}$ as function of the twist angle  $\theta$ for different combinations of $(U,\epsilon_r)$ and   $(n,N)=(10,12)$. 
\justifying
	}\label{fig:energetics}
\end{figure}

However, $\mathcal M_\text{OM}$ is not the only contribution to $\mathcal M_T$. Further corrections arise, since the transverse components
$\mathcal{A}^{x,y}_i$ mix the two spin sectors and contribute to the skyrmion
energy at second order. As
\begin{align}
\mathcal{A}^x_x\mathcal{A}^y_y-\mathcal{A}^y_x\mathcal{A}^x_y=\vec{n}\cdot(\partial_x\vec{n}\times\partial_y\vec{n}),
\label{eq:flat}
\end{align}
(see End Matter), these band-mixing terms directly contribute to $\mathcal M_T$ and are expected to be equally important to the contribution from the orbital magnetization, as shown below numerically in Fig.~\ref{fig:energetics}.
 Finally, to second order in $\boldsymbol{\mathcal A}$, corrections from the interactions should also be taken into account, which we evaluate below by unrestricted
HF calculations.

\vspace{1em}
\textit{Doped quasiparticles vs\ skyrmions.}--- A texture carries the charge $Q=WC$ and therefore energetically competes with the addition of $|C|$ quasiparticles.  
Define $E_{B_L}$ $(E_{B_U})$ as the
minimum (maximum) of the lowest unoccupied (highest occupied) HF band, so that $\Delta_{\text{HF}}=E_{B_L}-E_{B_U}$ is the indirect band-gap, and let the chemical potential $\mu$ lie within it. Adding
$|C|$ electrons (holes) to the conduction (valence)-band edge then energetically costs
$|C|(E_{B_L}-\mu) \ [|C|(\mu-E_{B_U})]$. Subtracting these from the texture energies
$E_\pm$ from Eq.~\eqref{skyrenerg}, we get $\Delta_{\text{p}} \ (\Delta_{\text{m}})$ for hole doping $Q>0 \ (\text{electron doping }Q<0)$ as
\begin{align}
\Delta_{\text{p}/\text{m}} = 4\pi \rho_s-\frac{|C|}{2} \Delta_\text{HF}-\text{sgn}[QC]\mathcal{M}_T .
\label{Criet}
\end{align}
A negative value of $\Delta_{\text{p}/\text{m}}$ implies that forming a topological texture is energetically cheaper than adding $|C|$ quasiparticles.
Here, we use a convention in which $\mu$ lies in the middle of the HF band-gap; $\mu=(E_{B_U}+E_{B_L})/2$. This allows for a direct comparison of $\mathcal M_T$ to, e.g.,  $4\pi \rho_s-\frac{|C|}{2} \Delta_\text{HF}$. In general, $\mathcal M_T \rightarrow\mathcal M_T-C \delta \mu$ when $\mu\rightarrow\mu+\delta\mu$ (Streda formula), but
 $\Delta_{\text{p}/\text{m}}$ are independent of $\mu$ as we compare states with the same number of particles.
In detail, if  $4\pi\rho_s<\frac{|C|}{2}\Delta_{\text{HF}}$, it is guaranteed that $\Delta_{\text{p}}$ or/and $\Delta_{\text{m}}$ are negative and therefore electron or/and hole doping leads to topological textures. In contrast, when $4\pi\rho_s>\frac{|C|}{2}\Delta_{\text{HF}}$, topological textures are created only when $|\mathcal M_T|$ is sufficiently large.

\vspace{1em}
\textit{Twisted mono-bilayer graphene.}--- As mentioned in the introduction, we use TMBG as a concrete example to estimate $\rho_s$ and $\mathcal{M}_T$. We defer the details of its single-particle Hamiltonian with a twist angle $\theta$ and an interlayer potential difference $U$ induced by a displacement field to the supplementary material \cite{SM}.

Figure \ref{FigSPTMBG}a shows a valley-resolved single-particle band structure of TMBG for $\theta = 1.3^{\circ}$ and $U=28 \ \textrm{meV}$. We fill electrons or holes into the blue conduction band with $|C|=2$, 
and a sign depending on the polarized valley. We obtain QAH states by filling a single flavor of the Chern band entirely
for $\theta =1.0^{\circ}\sim 1.5^{\circ}$ and $ U=8 \sim 40 \ \text{meV}$.

\vspace{1em}
\textit{HF calculation.}--- To consider interaction effects, we perform the self-consistent HF calculation based on Ref.~\cite{park2026tuning}. Since we focus on the fully valley-polarized state, we will consider a single valley $K$ only for the calculation. We use the normal ordered density-density Coulomb interaction
\begin{align}
H_V=\frac{1}{2A}\sum_{\vec{q}\in\mathbbm{R}^2}V_{\vec{q}}:\hat\rho_{\vec{q}}\hat\rho_{-\vec{q}}:,\label{densitydensity}
\end{align}
with normal ordering $::$, density operator $\hat\rho_{\vec{q}} \equiv \sum\limits_{\vec{k}} c^{\dagger}_{\vec{k}}\Lambda(\vec{k},\vec{q})c_{\vec{k}+\vec{q}}$, band creation operator $c^{\dagger}_{\vec{k}}$, form factor $\Lambda(\vec{k},\vec{q})=\braket{u_{\vec{k}}|u_{\vec{k}+\vec{q}}}$, single-particle wavefunction $|u_{\vec{k}}\rangle$, and total system size $A$. We use double-gate screened potential; $V_{\vec{q}} = \frac{e^2}{2\epsilon_0\epsilon_r|\vec{q}|}\textrm{tanh}(|\vec{q}|d)$, with vacuum permittivity $\epsilon_0$, relative permittivity $\epsilon_r$, and screening length $d$. In our work, we fix $d = 40 \ \textrm{nm}$ and tune $\epsilon_r=5\sim14$.

With a mean field decoupling of Eq.\ \eqref{densitydensity}, we characterize the HF Hamiltonian with the translational invariant correlator $P_{\vec{k}} \equiv\braket{c^{\dagger}_{\vec{k}}c_{\vec{k}}}$. For the HF calculation, we start with an initial ansatz of $P_{\vec{k}}$ as the maximally spin polarized state and iterate until $P_{\vec{k}}$ converges. For computational efficiency, we project the HF Hamiltonian onto a single conduction band as active bands. See Ref.~\cite{park2026tuning} for further details.

Fig.\ \ref{FigSPTMBG}(b,c) show the HF band structure of the ferromagnetic Chern insulator $(C=2)$ from TMBG and its Berry curvature at filling $\nu=1$. We clearly see the positive HF band-gap $\Delta_{\text{HF}}$ of this state. In addition, Fig.\ \ref{FigSPTMBG}(d,e) show $\Delta_{\text{HF}}$ for $U=28,40 \ \text{meV}$ as a function of $(\theta,\epsilon_r)$ at $\nu=1$, showing the stabilization of the ferromagnetic Chern insulator over a wide parameter regime.

\vspace{1em}
\textit{Extracting spin stiffness.}---
To compute the spin stiffness 
$\rho_s$, we induce a helical spin texture
$\vec n(\vec r)=\vec n_h(\vec r)$ within our HF calculation in real space
\begin{align}
\vec n_h(\vec r)=
\bigl(\cos[\vec G_B\cdot\vec r],
      \sin[\vec G_B\cdot\vec r],0\bigr),
\end{align}
with an external Zeeman field
$\vec B(\vec r)=-B_0\vec n_h(\vec r)$.
We choose $\vec G_B=\vec G_0/M$, with positive integers
$M\gg 1$ and nearest moir\'e reciprocal vector $\vec{G}_0$.

Fortunately, the energy of this state can be computed
\emph{without} enlarging the unit cell by a factor of $M$.
To this end, we exploit the $SU(2)$ spin-rotation symmetry
of the system and perform a unitary transformation
\begin{equation}
\mathcal{U}(\vec r)=e^{i\vec G_B\cdot\vec r\,s_z/2}\in SU(2),
\qquad H'=\mathcal{U}H\mathcal{U}^\dagger.
\end{equation}
This has two effects: first, it maps $\vec{B}(\vec{r})$ to the uniform
field $\vec B'=(-B_0,0,0)$; second, it shifts
the electron momenta according to
$
\vec k\to
\vec k-\frac{\vec G_B}{2}s_z$.
Since $(\nabla\vec n_h)^2=|\vec{G}_B|^2$, the energy density relative to the uniform
ferromagnet is
$
\delta\mathcal E_h
=\frac{\rho_s}{2}|\vec{G}_B|^2$.
Consequently, for $M \gg 1$, we get
\begin{equation}
\Delta E(M)\equiv E(M)-E(M=\infty)
\approx \frac{A_M\rho_s |\vec{G}_0|^2}{2M^2},
\label{eq:stiffness_scaling}
\end{equation}
with moir\'e unit cell area $A_M$.
We extract $\rho_s$ from the coefficient of $1/M^2$ \cite{SM}.

\vspace{1em}
\textit{Determining topological magnetization.}---
Next, to estimate $\mathcal M_T$, we first set up a system containing $N\times N$ moir\'e unit cells with periodic boundary conditions, and initialize the self-consistent HF iterations by a topological texture with $W=\pm1$ for an electronic state doped by two electrons or holes per $N\times N$ moir\'e unit cell~\cite{SM}.

We define $E^{[n]}_{\pm}(N)$ as the energy of the HF state after $n$ iterations for $W=\pm 1$ with $N\times N$ system size. Then, we compute their difference (see Eq.~\ref{skyrenerg})
\begin{align}
\Delta^{[n]}(N)=E^{[n]}_+(N)-E^{[n]}_-(N)\approx -2 \mathcal{M}_T\label{MMest}.
\end{align}
Fortunately, this quantity converges rapidly with $N$, corrections $\sim 1/N^2$ can practically be neglected for $N\gtrsim 8$. Furthermore,  it is also practically independent of $n\leq20$ for all parameters investigated.
There are two main reasons why $\Delta^{[n]}(N)$ and thus $\mathcal M_T$ shows only minor finite size effects. First, $\mathcal M_T$ is the prefactor of a topological term and thus the precise form of $\vec n(\vec r)$ is irrelevant, only the winding number $W$ counts. Second, a more detailed analysis shows that leading finite-size corrections (from boundary conditions, Coulomb interactions and leading anisotropy terms) are even in $W$ and thus cancel in our estimate of $\mathcal M_T$ \cite{SM}.

While $\Delta^{[n]}(N)$ is almost not affected by finite size effects, this is not the case for HF energies $E^{[n]}_{\pm}(N)$, which obtains huge corrections linear in $1/N$. They arise mainly from the incompatibility of the 
 Belavin-Polyakov solution~\cite{BelavinPolyakov1975} with periodic boundary conditions, inducing a force which shrinks a skyrmion diameter and competes with repulsive forces from the Coulomb interaction; see End Matter.
 For the system sizes investigated, $N\le 12$, the effect is so large, that finite-size energies of skyrmion solutions are always too high to be stable and thus the skyrmion solution ultimately collapses for a large number of HF iterations, $n\gtrsim 300$. As discussed above, this does, however, {\em not} affect our estimate of $\mathcal M_T$ and condition Eq.~\eqref{Criet},
 as we obtain $\rho_s$ from an independent calculation.

\begin{figure}[t]
	\centering
	\includegraphics[height= \linewidth, width = 0.78\linewidth]{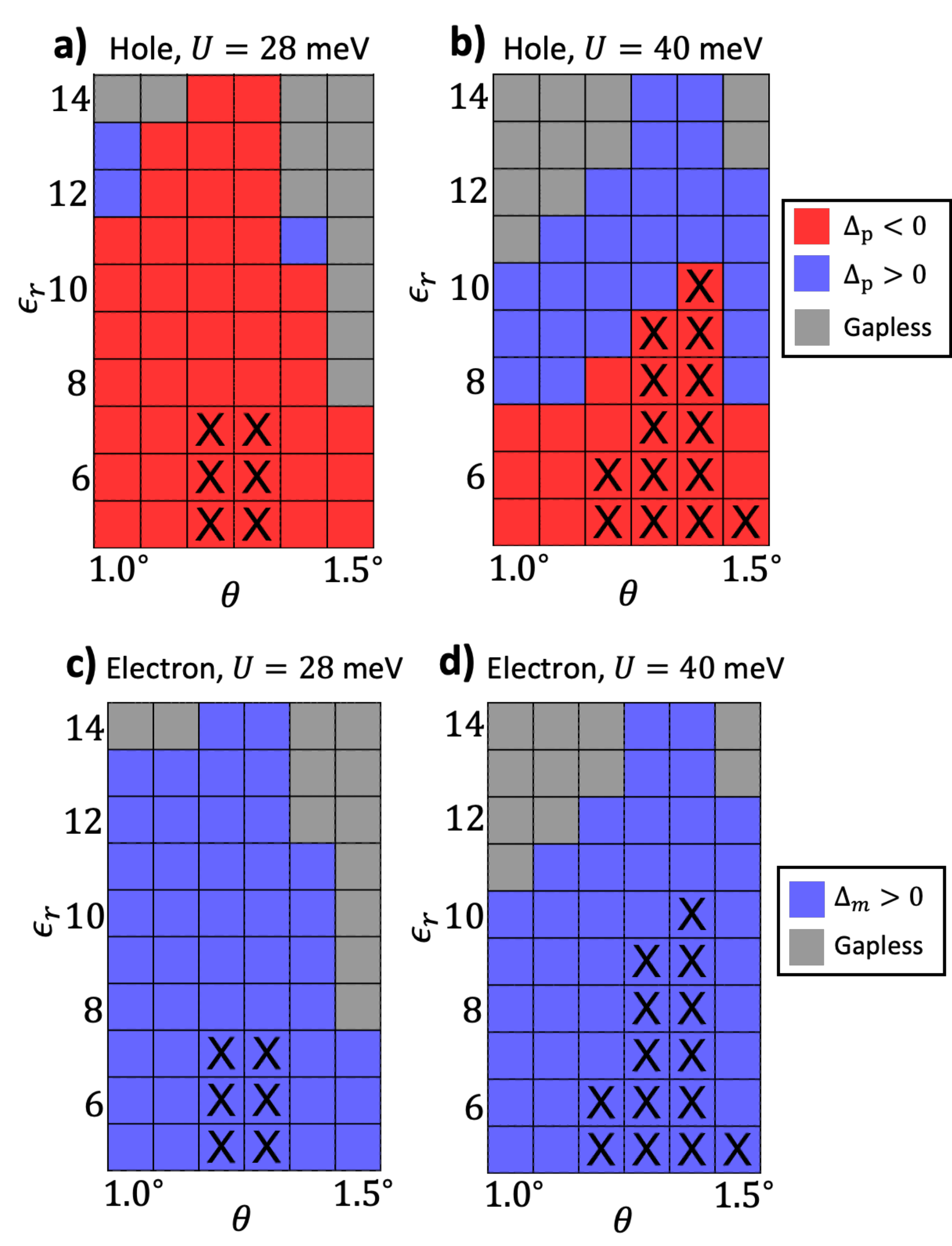}
	\caption{{\bf Phase diagram of TMBG for $C=2$ band}
\justifying Phase diagram for hole and electron doping with different interlayer potential differences $U=28, 40 \ \text{meV}$ as a function of twist angle $\theta$ and relative permittivity $\epsilon_r$. Topological magnetic textures are predicted in the red regions only for hole doping; see ({\bf a,b}). The cross shows the parameter region where $8\pi \rho_s < |C|\Delta_{\text{HF}}= 2\Delta_{\text{HF}}.$ The system size is $12\times 12$.}\label{Fig:phasedia}
\end{figure}

\vspace{1em}
\textit{Results and phase diagram.}---After establishing a numerical method to compute 
$\rho_s$, 
$\mathcal M_T$ and 
$\Delta_{\text{HF}}$, we can analyze the results.
Fig.~\ref{fig:energetics}(a-d) shows $\mathcal{M}_T$, $\mathcal{M}_{\text{OM}}$, $4\pi\rho_s$ and $4\pi\rho_s-\Delta_{\text{HF}}$ as a function of $\theta$ for different parameter sets of $(U,\epsilon_r)$. As expected from our analytical arguments, $\mathcal{M}_T$ and $\mathcal{M}_{\text{OM}}$ have a similar order of magnitude, similar to $4 \pi \rho_s$, but are clearly different. Importantly, for $C=2$ band, we should compare $4 \pi \rho_s-\Delta_{\text{HF}}$ to $\mathcal M_T$. For all parameters considered, $\mathcal M_T$ turns out to be substantially larger than  $4 \pi \rho_s-\Delta_{\text{HF}}$. This implies, [see Eq.~\eqref{Criet}], that hole-doping preferably induces a topological texture while for electron doping, higher bands are occupied.

Figure \ref{Fig:phasedia} shows the phase diagram for $C=2$ band from TMBG as a function of $(\theta,\epsilon_r)$ with $U=28,40 \ \textrm{meV}$. We distinguished the phases according to the sign of $\Delta_{\text{p}/\text{m}}$; see Eq.~\eqref{Criet}. In the grey regions, the system is gapless.
In the red region, we obtain topological textures upon hole doping. We have also marked the regime by crosses where $4 \pi \rho_s<\Delta_{\text{HF}}$. As discussed above, for this crossed regime, one can guarantee the existence of topological textures for electron or hole doping even without considering $\mathcal M_T$. The fact that the topological region extends far beyond these regions shows that $\mathcal{M}_T$ dominates the energetics of topological textures.

In addition, to show that this physics is not specific to the particular $C=2$ band of TMBG, we have also analyzed the negative $U$. There, the valley-$K$ polarized state is, within HF, a ferromagnetic Chern insulator with $C=-1$~\cite{SM}, such that a texture with $W=\pm1$ carries charge $\mp e$. For all parameters investigated, we find
$4\pi\rho_s>\frac{1}{2}\Delta_\text{HF}$.
Nevertheless, textures are stabilized in a small parameter regime, exclusively
because $|\mathcal{M}_T|$ is sufficiently large, with its negative sign
selecting again the hole-doped side. Hence, $\mathcal{M}_T$ is
mainly responsible for the formation of topological textures in this case.

\vspace{1em}
\textit{Conclusion.}--- We have studied the energetics of topological magnetic
textures in moir\'e Chern bands, when a ferromagnetic Chern insulator is doped
with a small density of  electrons or holes. Our main finding is that
-- besides the band-gap and the spin stiffness -- the topological
magnetization $\mathcal{M}_T$ is a decisive factor: it determines whether
topological magnetic textures emerge at all, and for which sign of the doping.
The topological magnetization is related to, but distinct from, the more
familiar orbital magnetization of Chern bands.

TMBG is an especially appealing platform
for this physics, as it can host a QAH state with $C=2$. Our calculations suggest
that hole doping can host topological textures. A smoking-gun
signature would be a large change of the ferromagnetic magnetization induced by tiny doping~\cite{Barrett1995}; it has been argued that in zero external magnetic field, the average
magnetization of a QAH state drops to zero for any finite
doping~\cite{Bomerich2020}.
In addition, for $|C|=2$, we expect an even-odd effect: a single doped
charge creates an ordinary quasiparticle, while a pair can bind into a topological texture. It would be interesting to study this physics --
which is also sensitive to magnetic boundary conditions -- in finite flakes. Our HF calculations predict a pronounced particle-hole asymmetry: only hole doping but not electron doping produces topological textures. In addition, as $W=1$ skyrmions are charge $2e$ bosons for $C=2$, an intriguing scenario is that they condense into a superconductor~\cite{zhang2019nearly}. Other interesting topics
are the flavor- and band-mixing effects on the energetics of topological textures~\cite{SU4skyrmions}, and the
interplay of magnetic textures with $C=\pm 2$ valley domain walls.

\vspace{1em}
\textit{Acknowledgments.}--- We thank Laura Classen, Andreas P.\ Schnyder, Ashvin Vishwanath, Eslam Khalaf and Yves\ H.\ Kwan for discussions. J.P. acknowledges Kwanjeong Educational Foundation for the support. A.R. acknowledges funding from the Deutsche
Forschungsgemeinschaft (DFG, German Research Foundation)
under Project No. 277146847 (CRC 1238, project C02 and C04). We have used Claude Opus 5 and chatGPT (GPT 6.2) for proof-reading of the full text, improvement of selected paragraphs, brainstorming of analytical arguments and improving the computational efficiency for numerical codes.

\bibliography{topoMag_Refs}

@misc{NoteConvention,
  note = {In our convention a skyrmion (antiskyrmion) carries winding number
          $W=+1$ ($W=-1$), and $\vec{n}$ is the spin polarization. Choosing
          $\vec{n}$ along the magnetization instead reverses the sign of $W$
          and $\mathcal M_T$.}
}

@misc{SM,
  note = {See Supplemental Material at [URL will be inserted by publisher]
          for the gradient expansion,
          details of the
          Hartree-Fock calculations, the
          extraction of $\rho_s$ and $\mathcal M_T$ and results for the $C=-1$ band.}
}

@article{muehlbauer09,
author = {S. Mühlbauer  and B. Binz  and F. Jonietz  and C. Pfleiderer  and A. Rosch  and A. Neubauer  and R. Georgii  and P. Böni },
title = {Skyrmion Lattice in a Chiral Magnet},
journal = {Science},
volume = {323},
number = {5916},
pages = {915-919},
year = {2009},
doi = {10.1126/science.1166767},
URL = {https://www.science.org/doi/abs/10.1126/science.1166767}}

@article{SU4skyrmions,
  title = {${SU(4)}$ Skyrmions in the $\ensuremath{\nu}=\ifmmode\pm\else\textpm\fi{}1$ Quantum Hall State of Graphene},
  author = {Lian, Y. and Rosch, A. and Goerbig, M. O.},
  journal = {Phys. Rev. Lett.},
  volume = {117},
  issue = {5},
  pages = {056806},
  numpages = {5},
  year = {2016},
  month = {Jul},
  publisher = {American Physical Society},
  doi = {10.1103/PhysRevLett.117.056806},
  url = {https://link.aps.org/doi/10.1103/PhysRevLett.117.056806}
}

@article{NiuReview2010,
  title = {Berry phase effects on electronic properties},
  author = {Xiao, Di and Chang, Ming-Che and Niu, Qian},
  journal = {Rev. Mod. Phys.},
  volume = {82},
  issue = {3},
  pages = {1959--2007},
  numpages = {0},
  year = {2010},
  month = {Jul},
  publisher = {American Physical Society},
  doi = {10.1103/RevModPhys.82.1959},
  url = {https://link.aps.org/doi/10.1103/RevModPhys.82.1959}
}

@article{gao2026microscopic,
  title = {Microscopic Theory of Spin Polarons in Chern Ferromagnets},
  author = {Gao, Qiang and Khalaf, Eslam},
  journal = {Phys. Rev. Lett.},
  volume = {137},
  issue = {22},
  pages = {226503},
  numpages = {10},
  year = {2026},
  month = {Nov},
  publisher = {American Physical Society},
  doi = {10.1103/8mtx-9bv4},
  url = {https://link.aps.org/doi/10.1103/8mtx-9bv4}
}

@article{waters2025Chern,
  title={Chern insulators at integer and fractional filling in moir{\'e} pentalayer graphene},
  author={Waters, Dacen and Okounkova, Anna and Su, Ruiheng and Zhou, Boran and Yao, Jiang and Watanabe, Kenji and Taniguchi, Takashi and Xu, Xiaodong and Zhang, Ya-Hui and Folk, Joshua and others},
  journal={Physical Review X},
  volume={15},
  number={1},
  url={https://journals.aps.org/prx/abstract/10.1103/PhysRevX.15.011045},
  pages={011045},
  year={2025},
  publisher={APS}
}

@article{xie2025tunable,
  title={Tunable fractional Chern insulators in rhombohedral graphene superlattices},
  author={Xie, Jian and Huo, Zihao and Lu, Xin and Feng, Zuo and Zhang, Zaizhe and Wang, Wenxuan and Yang, Qiu and Watanabe, Kenji and Taniguchi, Takashi and Liu, Kaihui and others},
  journal={Nature Materials},
  volume={24},
  url={https://www.nature.com/articles/s41563-025-02225-7},
  number={7},
  pages={1042--1048},
  year={2025},
  publisher={Nature Publishing Group UK, London}
}

@article{tan2025ideal,
  title={The ideal limit of rhombohedral graphene: Dynamical skyrmion lattices and their excitations},
  author={Tan, Tixuan and Ledwith, Patrick J and Devakul, Trithep},
  url={https://arxiv.org/abs/2511.07402v2},
  journal={arXiv preprint arXiv:2511.07402},
  year={2025}
}

@article{may2026skyrmion,
  title={Skyrmion Fractional Chern Insulator: An Intrinsically Multiband Route to Fractionalization in Rhombohedral Graphene},
  author={May-Mann, Julian and Tan, Tixuan and Ledwith, Patrick J and Shi, Zhengyan Darius and Devakul, Trithep},
  url={https://arxiv.org/abs/2608.14535},
  journal={arXiv preprint arXiv:2608.14535},
  year={2026}
}

@article{guan2023unconventional,
  title={Unconventional flat Chern bands and 2e charges in skyrmionic moir{\'e} superlattices},
  author={Guan, Yifei and Yazyev, Oleg V and Kruchkov, Alexander},
  journal={Nano Letters},
  volume={23},
  number={10},
  pages={4209--4215},
  year={2023},
  url={https://pubs.acs.org/nalefd/article-abstract/23/10/4209/869411/Unconventional-Flat-Chern-Bands-and-2e-Charges-in?redirectedFrom=fulltext},
  publisher={ACS Publications}
}

@article{park2026tuning,
  title={Tuning correlated states of twisted mono-bilayer graphene with proximity-induced spin-orbit coupling},
  author={Park, Jeyong and Luo, Mingdi and Rademaker, Louk and Smet, Jurgen and Scheurer, Mathias S and Classen, Laura},
  journal={Physical Review Research},
  volume={8},
  number={3},
  pages={033225},
  year={2026},
  url={https://journals.aps.org/prresearch/abstract/10.1103/xr1t-173x},
  publisher={APS}
}

@article{park2023network,
  title={Network of chiral one-dimensional channels and localized states emerging in a moir{\'e} system},
url = {https://iopscience.iop.org/article/10.1088/2053-1583/acdd82/meta},
  author={Park, Jeyong and Gresista, Lasse and Trebst, Simon and Rosch, Achim and Park, Jinhong},
  journal={2D Materials},
  volume={10},
  number={3},
  pages={035033},
  year={2023},
  publisher={IOP Publishing}
}

@article{song2026emerging,
  title={Emerging network model in a twisted monolayer--rhombohedral graphene},
  author={Song, Juyoung and Park, Jeyong and Park, Jinhong},
  journal={Journal of the Korean Physical Society},
  pages={1--10},
  year={2026},
  url={https://link.springer.com/article/10.1007/s40042-026-01711-8},
  publisher={Springer}
}

@article{polshyn2020electrical,
  title={Electrical switching of magnetic order in an orbital Chern insulator},
  author={Polshyn, Hryhoriy and Zhu, Jihang and Kumar, Manish A and Zhang, Yuxuan and Yang, Fangyuan and Tschirhart, Charles L and Serlin, Marec and Watanabe, Kenji and Taniguchi, Takashi and MacDonald, Allan H and others},
url={https://www.nature.com/articles/s41586-020-2963-8},
  journal={Nature},
  volume={588},
  number={7836},
  pages={66--70},
  year={2020},
  publisher={Nature Publishing Group UK London}
}

@article{park2020gate,
  title={Gate-tunable topological flat bands in twisted monolayer-bilayer graphene},
url={https://journals.aps.org/prb/abstract/10.1103/PhysRevB.102.035411},
  author={Park, Youngju and Chittari, Bheema Lingam and Jung, Jeil},
  journal={Phys. Rev. B},
  volume={102},
  number={3},
  pages={035411},
  year={2020},
  publisher={APS}
}

@article{rademaker2020topological,
  title={Topological flat bands and correlated states in twisted monolayer-bilayer graphene},
url={https://journals.aps.org/prresearch/abstract/10.1103/PhysRevResearch.2.033150},
  author={Rademaker, Louk and Protopopov, Ivan V and Abanin, Dmitry A},
  journal={Phys. Rev. Res.},
  volume={2},
  number={3},
  pages={033150},
  year={2020},
  publisher={APS}
}

@article{chen2021electrically,
  title={Electrically tunable correlated and topological states in twisted monolayer--bilayer graphene},
  author={Chen, Shaowen and He, Minhao and Zhang, Ya-Hui and Hsieh, Valerie and Fei, Zaiyao and Watanabe, Kenji and Taniguchi, Takashi and Cobden, David H and Xu, Xiaodong and Dean, Cory R and others},
url ={https://www.nature.com/articles/s41567-020-01062-6},
  journal={Nature Physics},
  volume={17},
  number={3},
  pages={374--380},
  year={2021},
  publisher={Nature Publishing Group UK London}
}

@article{wang2025Chern,
  title={Chern-textured exciton insulators with valley spiral order in moir{\'e} materials},
  author={Wang, Ziwei and Kwan, Yves H and Wagner, Glenn and Simon, Steven H and Bultinck, Nick and Parameswaran, SA},
  journal={Physical Review B},
  volume={112},
  url={https://journals.aps.org/prb/abstract/10.1103/chsd-123t},
  number={3},
  pages={035130},
  year={2025},
  publisher={APS}
}

@article{zhu2020voltage,
  title={Voltage-controlled magnetic reversal in orbital Chern insulators},
url={https://journals.aps.org/prl/abstract/10.1103/PhysRevLett.125.227702},
  author={Zhu, Jihang and Su, Jung-Jung and MacDonald, Allan H},
  journal={Phys. Rev. Lett.},
  volume={125},
  number={22},
  pages={227702},
  year={2020},
  publisher={APS}
}

@Article{Nagaosa2013,
author={Nagaosa, Naoto
and Tokura, Yoshinori},
title={Topological properties and dynamics of magnetic skyrmions},
journal={Nature Nanotechnology},
year={2013},
month={Dec},
day={01},
volume={8},
number={12},
pages={899-911},
issn={1748-3395},
doi={10.1038/nnano.2013.243},
url={https://doi.org/10.1038/nnano.2013.243}
}

@article{qin2026engineering,
  title={Engineering electrically-switchable quantum anomalous Hall states by spin-orbit coupling},
  url={https://arxiv.org/abs/2606.13651},
  author={Qin, Maosen and Wang, Ziwei and Kim, Gyeongmin and Watanabe, Kenji and Taniguchi, Takashi and Simon, Steven H and Parameswaran, Siddharth A and Polshyn, Hryhoriy},
  journal={arXiv preprint arXiv:2606.13651},
  year={2026}
}

@article{xu2021tunable,
  title={Tunable van Hove singularities and correlated states in twisted monolayer--bilayer graphene},
url={https://www.nature.com/articles/s41567-021-01172-9},
  author={Xu, Shuigang and Al Ezzi, Mohammed M and Balakrishnan, Nilanthy and Garcia-Ruiz, Aitor and Tsim, Bonnie and Mullan, Ciaran and Barrier, Julien and Xin, Na and Piot, Benjamin A and Taniguchi, Takashi and others},
  journal={Nature Physics},
  volume={17},
  number={5},
  pages={619--626},
  year={2021},
  publisher={Nature Publishing Group UK London}
}

@article{dong2024chiral,
  title={Chiral Stoner magnetism in Dirac bands},
  author={Dong, Zhiyu and Levitov, Leonid},
  journal={Physical Review B},
  url={https://journals.aps.org/prb/abstract/10.1103/PhysRevB.110.104420},
  volume={110},
  number={10},
  pages={104420},
  year={2024},
  publisher={APS}
}

@article{yu2023spin,
  title={Spin skyrmion gaps as signatures of strong-coupling insulators in magic-angle twisted bilayer graphene},
  author={Yu, Jiachen and Foutty, Benjamin A and Kwan, Yves H and Barber, Mark E and Watanabe, Kenji and Taniguchi, Takashi and Shen, Zhi-Xun and Parameswaran, Siddharth A and Feldman, Benjamin E},
  journal={Nature Communications},
  volume={14},
  number={1},
  url={https://www.nature.com/articles/s41467-023-42275-6},
  pages={6679},
  year={2023},
  publisher={Nature Publishing Group UK, London}
}

@article{polshyn2022topological,
  title={Topological charge density waves at half-integer filling of a moir{\'e} superlattice},
url={https://www.nature.com/articles/s41567-021-01418-6},
  author={Polshyn, Hryhoriy and Zhang, Yuxuan and Kumar, Manish A and Soejima, Tomohiro and Ledwith, Patrick and Watanabe, Kenji and Taniguchi, Takashi and Vishwanath, Ashvin and Zaletel, Michael P and Young, Andrea F},
  journal={Nature Physics},
  volume={18},
  number={1},
  pages={42--47},
  year={2022},
  publisher={Nature Publishing Group UK London}
}

@article{zhang2019nearly,
  title={Nearly flat Chern bands in moir{\'e} superlattices},
  author={Zhang, Ya-Hui and Mao, Dan and Cao, Yuan and Jarillo-Herrero, Pablo and Senthil, T},
  journal={Physical Review B},
  volume={99},
  number={7},
  pages={075127},
  year={2019},
  url={https://journals.aps.org/prb/abstract/10.1103/PhysRevB.99.075127},
  publisher={APS}
}

@article{kwan2022skyrmions,
  title={Skyrmions in twisted bilayer graphene: stability, pairing, and crystallization},
  author={Kwan, Yves H and Wagner, Glenn and Bultinck, Nick and Simon, Steven H and Parameswaran, SA},
  journal={Physical Review X},
  volume={12},
  number={3},
  url={https://journals.aps.org/prx/abstract/10.1103/PhysRevX.12.031020},
  pages={031020},
  year={2022},
  publisher={APS}
}

@article{Skyrme1961,
  author  = {Skyrme, T. H. R.},
  title   = {A Non-Linear Field Theory},
  journal = {Proceedings of the Royal Society of London. Series A. Mathematical and Physical Sciences},
  volume  = {260},
  number  = {1300},
  pages   = {127--138},
  year    = {1961},
  doi     = {10.1098/rspa.1961.0018}
}

@article{Skyrme1962,
  author  = {Skyrme, T. H. R.},
  title   = {A Unified Field Theory of Mesons and Baryons},
  journal = {Nuclear Physics},
  volume  = {31},
  pages   = {556--569},
  year    = {1962},
  doi     = {10.1016/0029-5582(62)90775-7}
}

@article{BelavinPolyakov1975,
  author  = {Belavin, A. A. and Polyakov, A. M.},
  title   = {Metastable States of Two-Dimensional Isotropic Ferromagnets},
  journal = {JETP Letters},
  volume  = {22},
  pages   = {245--248},
  year    = {1975},
  note    = {Original: Pis'ma Zh. Eksp. Teor. Fiz. 22, 503--506 (1975)}
}

@article{Sondhi1993,
  author  = {Sondhi, S. L. and Karlhede, Anders and Kivelson, S. A. and Rezayi, E. H.},
  title   = {Skyrmions and the Crossover from the Integer to Fractional Quantum Hall Effect at Small {Z}eeman Energies},
  journal = {Physical Review B},
  volume  = {47},
  number  = {24},
  pages   = {16419--16426},
  year    = {1993},
  doi     = {10.1103/PhysRevB.47.16419}
}

@article{Barrett1995,
  author  = {Barrett, S. E. and Dabbagh, G. and Pfeiffer, L. N. and West, K. W. and Tycko, R.},
  title   = {Optically Pumped {NMR} Evidence for Finite-Size Skyrmions in {GaAs} Quantum Wells Near {L}andau Level Filling $\nu=1$},
  journal = {Physical Review Letters},
  volume  = {74},
  number  = {25},
  pages   = {5112--5115},
  year    = {1995},
  doi     = {10.1103/PhysRevLett.74.5112}
}

@article{Freimuth2013,
  author        = {Freimuth, Frank and Bamler, Robert and Mokrousov, Yuriy and Rosch, Achim},
  title         = {Phase-Space Berry Phases in Chiral Magnets: {Dzyaloshinskii-Moriya} Interaction and the Charge of Skyrmions},
  journal       = {Physical Review B},
  volume        = {88},
  number        = {21},
  pages         = {214409},
  year          = {2013},
  doi           = {10.1103/PhysRevB.88.214409}
}

@article{Sharpe2019,
  author        = {Sharpe, Aaron L. and Fox, Eli J. and Barnard, Arthur W. and Finney, Joe and Watanabe, Kenji and Taniguchi, Takashi and Kastner, M. A. and Goldhaber-Gordon, David},
  title         = {Emergent Ferromagnetism Near Three-Quarters Filling in Twisted Bilayer Graphene},
  journal       = {Science},
  volume        = {365},
  number        = {6453},
  pages         = {605--608},
  year          = {2019},
  doi           = {10.1126/science.aaw3780}
}

@article{Serlin2020,
  author        = {Serlin, M. and Tschirhart, C. L. and Polshyn, H. and Zhang, Y. and Zhu, J. and Watanabe, K. and Taniguchi, T. and Balents, L. and Young, A. F.},
  title         = {Intrinsic Quantized Anomalous Hall Effect in a Moir{\'e} Heterostructure},
  journal       = {Science},
  volume        = {367},
  number        = {6480},
  pages         = {900--903},
  year          = {2020},
  doi           = {10.1126/science.aay5533}
}

@article{Chen2020,
  author  = {Chen, Guorui and Sharpe, Aaron L. and Fox, Eli J. and Zhang, Ya-Hui and Wang, Shaoxin and Jiang, Lili and Lyu, Bosai and Li, Hongyuan and Watanabe, Kenji and Taniguchi, Takashi and Shi, Zhiwen and Senthil, T. and Goldhaber-Gordon, David and Zhang, Yuanbo and Wang, Feng},
  title   = {Tunable Correlated {Chern} Insulator and Ferromagnetism in a Moir{\'e} Superlattice},
  journal = {Nature},
  volume  = {579},
  pages   = {56--61},
  year    = {2020},
  doi     = {10.1038/s41586-020-2049-7}
}

@article{Cai2023,
  author        = {Cai, Jiaqi and Anderson, Eric and Wang, Chong and Zhang, Xiaowei and Liu, Xiaoyu and Holtzmann, William and Zhang, Yinong and Fan, Fengren and Taniguchi, Takashi and Watanabe, Kenji and Ran, Ying and Cao, Ting and Fu, Liang and Xiao, Di and Yao, Wang and Xu, Xiaodong},
  title         = {Signatures of Fractional Quantum Anomalous Hall States in Twisted {MoTe2}},
  journal       = {Nature},
  volume        = {622},
  pages         = {63--68},
  year          = {2023},
  doi           = {10.1038/s41586-023-06289-w}
}

@article{Zeng2023,
  author        = {Zeng, Yihang and Xia, Zhengchao and Kang, Kaifei and Zhu, Jiacheng and Kn{\"u}ppel, Patrick and Vaswani, Chirag and Watanabe, Kenji and Taniguchi, Takashi and Mak, Kin Fai and Shan, Jie},
  title         = {Thermodynamic Evidence of Fractional {Chern} Insulator in Moir{\'e} {MoTe2}},
  journal       = {Nature},
  volume        = {622},
  pages         = {69--73},
  year          = {2023},
  doi           = {10.1038/s41586-023-06452-3}
}

@article{Park2023,
  author        = {Park, Heonjoon and Cai, Jiaqi and Anderson, Eric and Zhang, Yinong and Zhu, Jiayi and Liu, Xiaoyu and Wang, Chong and Holtzmann, William and Hu, Chaowei and Liu, Zhaoyu and Taniguchi, Takashi and Watanabe, Kenji and Chu, Jiun-haw and Cao, Ting and Fu, Liang and Yao, Wang and Chang, Cui-Zu and Cobden, David and Xiao, Di and Xu, Xiaodong},
  title         = {Observation of Fractionally Quantized Anomalous Hall Effect},
  journal       = {Nature},
  volume        = {622},
  pages         = {74--79},
  year          = {2023},
  doi           = {10.1038/s41586-023-06536-0}
}

@article{Bomerich2020,
  author        = {B{\"o}merich, Thomas and Heinen, Lukas and Rosch, Achim},
  title         = {Skyrmion and Tetarton Lattices in Twisted Bilayer Graphene},
  journal       = {Physical Review B},
  volume        = {102},
  number        = {10},
  pages         = {100408},
  year          = {2020},
  doi           = {10.1103/PhysRevB.102.100408}
}

@article{Chatterjee2020,
  author        = {Chatterjee, Shubhayu and Bultinck, Nick and Zaletel, Michael P.},
  title         = {Symmetry Breaking and Skyrmionic Transport in Twisted Bilayer Graphene},
  journal       = {Physical Review B},
  volume        = {101},
  number        = {16},
  pages         = {165141},
  year          = {2020},
  doi           = {10.1103/PhysRevB.101.165141}
}

@article{Khalaf2021,
  author        = {Khalaf, Eslam and Chatterjee, Shubhayu and Bultinck, Nick and Zaletel, Michael P. and Vishwanath, Ashvin},
  title         = {Charged Skyrmions and Topological Origin of Superconductivity in Magic-Angle Graphene},
  journal       = {Science Advances},
  volume        = {7},
  number        = {19},
  pages         = {eabf5299},
  year          = {2021},
  doi           = {10.1126/sciadv.abf5299}
}

@article{KhalafVishwanath2022,
  author        = {Khalaf, Eslam and Vishwanath, Ashvin},
  title         = {Baby Skyrmions in {Chern} Ferromagnets and Topological Mechanism for Spin-Polaron Formation in Twisted Bilayer Graphene},
  journal       = {Nature Communications},
  volume        = {13},
  pages         = {6245},
  year          = {2022},
  doi           = {10.1038/s41467-022-33673-3}
}

@article{lu2024fractional,
  title={Fractional quantum anomalous Hall effect in multilayer graphene},
  author={Lu, Zhengguang and Han, Tonghang and Yao, Yuxuan and Reddy, Aidan P and Yang, Jixiang and Seo, Junseok and Watanabe, Kenji and Taniguchi, Takashi and Fu, Liang and Ju, Long},
  journal={Nature},
  volume={626},
  number={8000},
  pages={759--764},
  year={2024},
  url={https://www.nature.com/articles/s41586-023-07010-7},
  publisher={Nature Publishing Group UK, London}
}

@article{lu2025extended,
  title={Extended quantum anomalous Hall states in graphene/h{BN} moir{\'e} superlattices},
  author={Lu, Zhengguang and Han, Tonghang and Yao, Yuxuan and Hadjri, Zach and Yang, Jixiang and Seo, Junseok and Shi, Lihan and Ye, Shenyong and Watanabe, Kenji and Taniguchi, Takashi and others},
  journal={Nature},
  volume={637},
  number={8048},
  pages={1090--1095},
  year={2025},
  url={https://www.nature.com/articles/s41586-024-08470-1},
  publisher={Nature Publishing Group UK, London}
}

@article{li2022imaging,
  title={Imaging topological and correlated insulating states in twisted monolayer-bilayer graphene},
  author={Li, Si-yu and Wang, Zhengwen and Xue, Yucheng and Wang, Yingbo and Zhang, Shihao and Liu, Jianpeng and Zhu, Zheng and Watanabe, Kenji and Taniguchi, Takashi and Gao, Hong-jun and others},
  journal={Nature communications},
  volume={13},
  number={1},
  pages={4225},
  year={2022},
  url={https://www.nature.com/articles/s41467-022-31851-x},
  publisher={Nature Publishing Group UK, London}
}

@article{Xiao2005,
  author        = {Xiao, Di and Shi, Junren and Niu, Qian},
  title         = {Berry Phase Correction to Electron Density of States in Solids},
  journal       = {Physical Review Letters},
  volume        = {95},
  number        = {13},
  pages         = {137204},
  year          = {2005},
  doi           = {10.1103/PhysRevLett.95.137204}
}

@article{Thonhauser2005,
  author        = {Thonhauser, T. and Ceresoli, Davide and Vanderbilt, David and Resta, R.},
  title         = {Orbital Magnetization in Periodic Insulators},
  journal       = {Physical Review Letters},
  volume        = {95},
  number        = {13},
  pages         = {137205},
  year          = {2005},
  doi           = {10.1103/PhysRevLett.95.137205}
}

@article{Ceresoli2006,
  author        = {Ceresoli, Davide and Thonhauser, T. and Vanderbilt, David and Resta, R.},
  title         = {Orbital Magnetization in Crystalline Solids: Multi-Band Insulators, {Chern} Insulators, and Metals},
  journal       = {Physical Review B},
  volume        = {74},
  number        = {2},
  pages         = {024408},
  year          = {2006},
  doi           = {10.1103/PhysRevB.74.024408}
}

\clearpage
\newpage

\onecolumngrid            
\vspace{1em}
\begin{center}
  \textbf{End Matter}
\end{center}
\vspace{0.5em}
\twocolumngrid 
\textit{Origin of the topological magnetization and its relation to the orbital magnetization.}--- To analyze the energetics of a smooth texture oriented in the direction
$\vec{n}(\vec{r})$ with $|\vec n|=1$, it is useful to perform a local unitary
transformation $\mathcal{U}(\vec{r})\in SU(2)$, which rotates the spin polarization onto
the $z$ axis
\begin{align}
\mathcal{U}^\dagger(\vec{n}\cdot\boldsymbol{s})\mathcal{U}=s_z,   
\end{align}
where $s_a$ with $a\in\{x,y,z\}$ are the Pauli matrices in spin space and $\vec{s}=(s_x,s_y,s_z)$. As discussed in the main text [see Eq.~(\ref{Eq.SU2})], the
texture is thereby traded for an $SU(2)$ gauge field defined by
\begin{equation}
\boldsymbol{\mathcal A}_i=-i\mathcal{U}^\dagger\partial_i \mathcal{U}
=\frac{1}{2}\sum_{a\in\{x,y,z\}}\mathcal A_i^as_a\equiv\begin{pmatrix} \mathcal{A}_{i,\uparrow\uparrow}& \mathcal{A}_{i,\uparrow\downarrow} \\
          \mathcal{A}_{i,\downarrow\uparrow} &\mathcal{A}_{i,\downarrow\downarrow}\nonumber
             \end{pmatrix}.
\end{equation}
Within a rigid-band approximation in which the Hartree-Fock (HF)
potentials are not allowed to readjust, the HF Hamiltonian $H'_{\text{HF}}$ takes the
schematic form
\begin{equation}
H'_{\rm HF}=h_0(-i\nabla+\boldsymbol{\mathcal A})-\Delta_\text{ex} s_z ,
\label{eq:Hrot}
\end{equation}
where $\Delta_\text{ex}$ is the exchange field and $h_0$ is the effective HF Hamiltonian.

For a smooth texture with a diameter $R$, one has
$\boldsymbol{\mathcal A}\sim 1/R$, so that $\boldsymbol{\mathcal A}$ is
small and we can perform a perturbation theory with respect to $\boldsymbol{\mathcal{A}}$. To linear order in $\mathcal A$, only the diagonal
matrix elements in spin space; $\mathcal A_{i,\uparrow\uparrow}=
-\mathcal A_{i,\downarrow\downarrow}=\frac{1}{2}\mathcal A_i^z$ can contribute as the unperturbed system is spin-polarized and does not contain any spin-orbit interactions. These
term then acts exactly like a $U(1)$ gauge field, describing the Berry phase picked up
by an electron with a spin parallel or antiparallel to $\vec n$, thus
adiabatically following the magnetic texture. Since
\begin{equation}
\partial_x\mathcal A^z_y-\partial_y\mathcal A^z_x
=\vec{n}\cdot(\partial_x\vec{n}\times\partial_y\vec{n}),
\label{eq:curvz}
\end{equation}
electrons with spin parallel to $\vec n$, which couple to the $U(1)$
vector potential; $a_i=\mathcal A_{i,\uparrow\uparrow}=
\frac{1}{2}\mathcal A^z_i$, experience a magnetic field~\cite{dong2024chiral} $(\Phi_0=h/e)$
\begin{equation}
B_{\rm em}=\frac{\hbar}{e}\left(\partial_x a_y-\partial_y a_x\right)
=\frac{\Phi_0}{4\pi}\,
\vec{n}\cdot(\partial_x\vec{n}\times\partial_y\vec{n}) ,
\end{equation}
while electrons with antiparallel spin experience $-B_{\rm em}$. The energetics linear in such a magnetic field is well known as orbital magnetization \cite{Xiao2005,Thonhauser2005,Ceresoli2006,NiuReview2010}. The
 energy density is
$\delta\mathcal E_{\rm orb}=-(M_{\rm orb}^\uparrow-M_{\rm orb}^\downarrow)
B_{\rm em}$, where $M_{\rm orb}^{\uparrow,\downarrow}$ are the spin-resolved
orbital magnetizations for spin $\uparrow,\downarrow$, see \cite{SM}. For a texture
of winding number $W$, one obtains
\begin{equation}
\delta E_{\rm orb}
=\int d^2\vec{r}\, \delta\mathcal{E}_{\text{orb}}=-\Phi_0(M_{\rm orb}^\uparrow-M_{\rm orb}^\downarrow)\,W .
\label{eq:orbitenergy}
\end{equation}

Remarkably, there is also a contribution to second order in
$\boldsymbol{\mathcal A}$, which is proportional to $W$ as
well. To see this, it is useful to remember that $\mathcal{U}(\vec r)$ can be
viewed as a pure $SU(2)$ gauge transformation, so that the corresponding
non-abelian field strength vanishes;
$\partial_x\boldsymbol{\mathcal A}_y-\partial_y\boldsymbol{\mathcal A}_x
+i[\boldsymbol{\mathcal A}_x,\boldsymbol{\mathcal A}_y]=0$. Comparing the
$s_z$ component of this relation with Eq.~\eqref{eq:curvz}, one
finds that the antisymmetric combination of transverse fields,
\begin{equation}
\mathcal A^x_x\mathcal A^y_y-\mathcal A^y_x\mathcal A^x_y
=\partial_x\mathcal A^z_y-\partial_y\mathcal A^z_x=\vec{n}\cdot(\partial_x\vec{n}\times\partial_y\vec{n}),
\label{eq:flatapp}
\end{equation}
is proportional to the topological charge density as well. Note that this is not a
subleading contribution: since $\boldsymbol{\mathcal A}\sim1/R$, the curvature
of the diagonal component and the square of the transverse components are
both of order $1/R^2$. The adiabatic contribution from Eq.~\eqref{eq:orbitenergy}
and the second-order contribution (discussed below) therefore arise at the
same order of the gradient expansion, and neither may be dropped.

The off-diagonal components in spin space of $\boldsymbol{\mathcal A}$ induce
transitions between the two spin sectors. Expanding the corresponding
shift of the electronic energy to second order in $\boldsymbol{\mathcal{A}}$ generates
\begin{equation}
\delta\mathcal E_\perp=\frac{1}{2}\sum_{i,j}\sum_{a,b\in\{x,y\}}
K_{ij}^{ab}\,\mathcal A_i^a\mathcal A_j^b ,
\end{equation}
whose symmetric part contributes to the conventional spin stiffness
$\rho_s$, while its antisymmetric part is proportional to
$\mathcal A^x_x\mathcal A^y_y-\mathcal A^y_x\mathcal A^x_y$ and hence, by
Eq.~\eqref{eq:flatapp}, provides a further contribution to $\mathcal M_T$
which cannot be neglected.

At second order in $\boldsymbol{\mathcal A}$, the mean field furthermore
readjusts in response to the perturbation, so that the
rigid-band approximation fails. The linear change of the HF
potentials can be captured by solving a Bethe-Salpeter equation in the
static limit, with the HF interaction kernel. Alternatively,
one can directly solve the HF equations in the presence of a
skyrmion texture, as done in the main text.

\vspace{1em}
\textit{Finite-size and iteration corrections.}--- As pointed out in the main text, we observe numerically within our model large finite size corrections to $E_\pm^{[n]}(N)$ and, more importantly, for most parameters and accessible values of $N$, we observe numerically that the skyrmion radius $R$ shrinks for a large number $n$ of HF iterations and ultimately collapses into a trivial state $(W=0)$ for  $n\gtrsim 300$. Below, we discuss the origin of these finite-size effects and why we can nevertheless use the data for smaller $(n,N)$ to compute $\mathcal M_T$ reliably.

\begin{figure}[t]
	\centering
	\includegraphics[width= \linewidth]{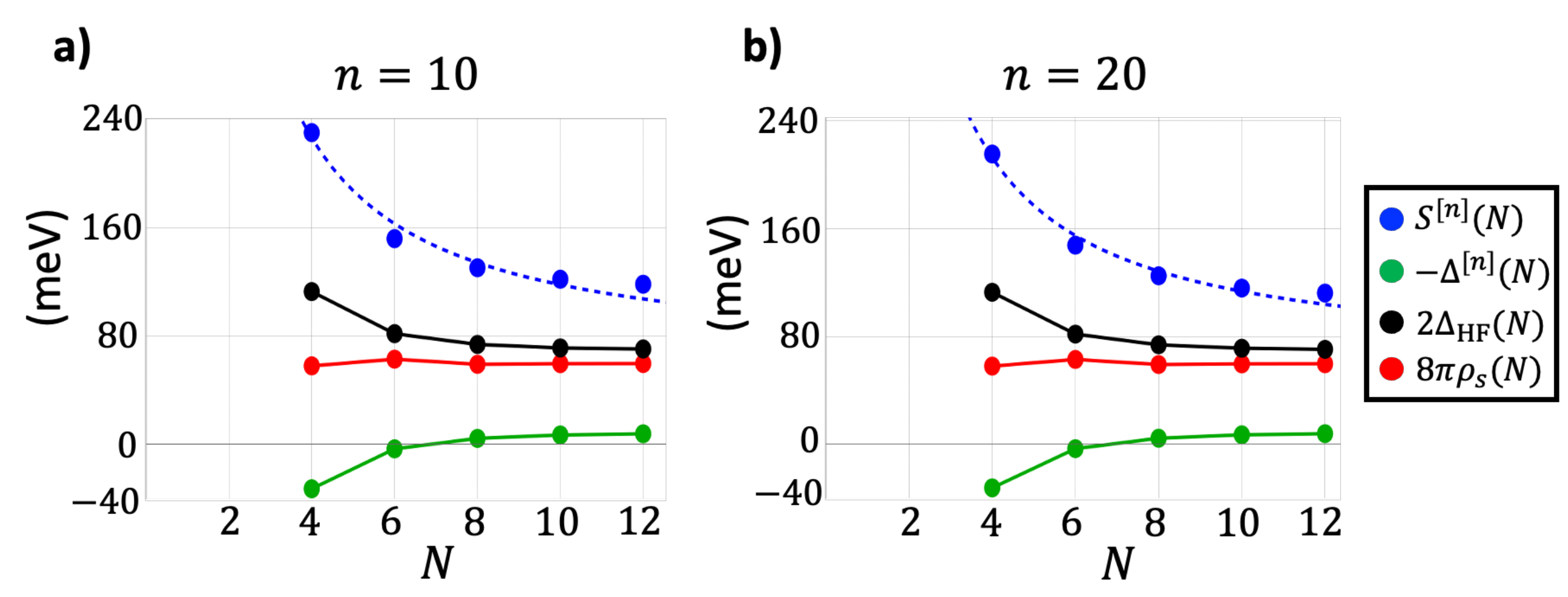}
	\caption{{\bf Finite size corrections of skyrmion energetics}
\justifying $S^{[n]}(N)$, $-\Delta^{[n]}(N)$, $2\Delta_{\text{HF}}(N)$ and $8\pi \rho_s(N)$ as a function of system size $N$ for two different numbers of iterations (\textbf{a}) $n= 10$ (\textbf{b}) $n= 20$. The blue dashed line shows the numerically fitted function of $S^{[n]}(N)$ from Eq.~\eqref{FittS}, whose $N\to\infty$ asymptote is fixed to the independently computed value of $8\pi\rho_s$~\cite{SM}. We used $\theta=1.2^{\circ}, \ U=28 \ \text{meV}, \ \epsilon_r=5$.
\label{endmatterfinitecorrections}}
\end{figure}

 To analyze the finite-size effect, we compute the energy $E^{[n]}_\pm(N)$ of the skyrmion $(+)$ and antiskyrmion $(-)$ texture for small $N\leq12$ and $n\le 20$, where $W$ remains $\pm1$~\cite{SM}. In Fig.~\ref{endmatterfinitecorrections} we show both the difference $\Delta^{[n]}(N)\approx -2 \mathcal M_T$, Eq.~\eqref{MMest}, and the sum of these energies, subtracting twice the energy of the $\nu=1$ ferromagnet [$E_{\text{FM}}(N)$];
\begin{align}
S^{[n]}(N)=E^{[n]}_+(N)+E^{[n]}_-(N)-2 E_\text{FM}(N).\label{totalskyr}
\end{align}
According to Eq.~\eqref{skyrenerg}, $S^{[n]}(N)$ should be extrapolated to $8 \pi \rho_s$. However, our numerics shows large finite-size corrections
\begin{align}
S^{[n]}(N) \simeq 8\pi \rho_s+\frac{F^{[n]}_{1}}{N}+\frac{F^{[n]}_{2}}{N^2}+O(N^{-3}),\label{FittS}
\end{align}
see Figure~\ref{endmatterfinitecorrections}. For $N\leq12$, we clearly see that
$S^{[n]}(N)$ is massively overestimated due to these finite-size effects. For example, our numerics gives $\left(F_1^{[10]},F_2^{[10]}\right)\simeq (526,562) \ \text{meV}$ and $\left(F_1^{[20]},F_2^{[20]}\right)\simeq (488,496) \ \text{meV}$. This leads HF energy to be overestimated by a large factor, for example, $S^{[20]}(12)/8\pi\rho_s\simeq1.87$, rendering the skyrmion to be energetically unstable. As we can extract the asymptotic value of $\rho_s$ from the independent calculation, a direct extrapolation of $S^{[n]}(N)$ towards large $(n,N)$ is not necessary. Using Eq.~\eqref{Criet} and the extracted parameters, we can use this fit
to estimate $N$, where the skyrmion energy is below the energy of the doped HF solution. From Fig.~\ref{endmatterfinitecorrections}, we estimate from this condition that the skyrmion solution is stable for $N\gtrsim 30$. This value will, however, depend on the type of spin texture used and might be lower for tetarton lattices \cite{Bomerich2020}.

Our main goal is, however, to estimate $\mathcal M_T$, which is odd in $W$. As discussed in the main text
\begin{align}
\Delta^{[n]}(N)=E^{[n]}_+(N)-E^{[n]}_-(N)\approx -2 \mathcal{M}_T\label{MMest}.
\end{align}
 turns out to show much less  finite-size effects and, importantly, is practically independent of $n\leq20$ for all parameters investigated; see Fig.~\ref{endmatterfinitecorrections}.

Why do we obtain large finite-size corrections for $S^{[n]}(N)$, but not $\Delta^{[n]}(N)$, and what is the force leading to a collapse of the skyrmion solution for large $n$? Both can be understood by analyzing subleading corrections to Eq.~\eqref{skyrenerg}.
The most important source of correction is that for $W=\pm 1$, the periodic boundary conditions are not compatible with the ideal Belavin-Polyakov skyrmion~\cite{BelavinPolyakov1975}. As the spin-stiffness in Eq.\ $\eqref{eq:e}$ is scale invariant, the periodic boundary conditions give rise to corrections $\sim\rho_s (R/N)^2$, with skyrmion radius $R$ (in units of the moir\'e lattice constant $a_m$) and unit-cell size $N$. This gives rise to a force proportional to $1/N^2$ which favors smaller $R$ and is most likely responsible for the collapse of the skyrmion solution observed numerically. 
For large $N$, this force competes with Coulomb interactions which favors 
larger $R$. Screened Coulomb interactions provide a correction \cite{SM}
 $\sim V_0/(a_m R)^2$. Optimizing with respect to $R$, the interplay of both terms gives rise to a correction of the order $\sim\sqrt{V_0 \rho_s}/(a_m N)$ for $a_m R$ large compared to the screening length $d$ of the Coulomb potential, or, equivalently, $N \gtrsim \left(d/{a_m}\right)^{3/2} \left(\rho_s \epsilon_0 \epsilon_r a_m/e^2\right)^{1/2} $.

However, importantly,  leading finite size corrections arising from $\rho_s$, the Coulomb interactions and leading anisotropy terms cancel in our estimate for $\mathcal M_T$.  Consider the (screened or unscreened) Coulomb interactions $V(\vec{r})$ and the leading third-order anisotropy term~\cite{SM}
\begin{align} \delta E=&\frac{C^2}{2}\!\iint\! d^2\vec{r}\, d^2\vec{r}'\,
   \rho(\mathbf{r})\,V(\mathbf{r}-\mathbf{r}')\,\rho(\mathbf{r}') \nonumber \\
    &\qquad +
\lambda \int d^2\vec{r} \,\vec{n}\cdot\left[\partial_x\vec{n} \times
     (\partial_x^2 - 3\partial_y^2)\vec{n}\right]\label{Eq. anisotropy},
     \end{align}
with
$\rho(\mathbf{r}) = \frac{1}{4\pi}\,\vec{n}\cdot(\partial_x\vec{n}\times\partial_y\vec{n})$. The transformation $y \to -y$ maps $\rho \to -\rho$ and thus $W \to - W$. While this is not a microscopic symmetry of TMBG, this transformation leaves  $\delta E$ and $\frac{\rho_s}{2} (\nabla \vec n)^2$ invariant. Thus, these leading corrections are even under $W\rightarrow -W$ and thus irrelevant for the computation of  $\mathcal M_T$. Furthermore, as discussed in the main text,  $\mathcal M_T$ is the prefactor of the winding number $W$. Thus, $W$ is the only information in $\vec n$ which enters and it is not necessary to obtain an optimized field configuration to determine $\mathcal M_T$.

\clearpage
\newpage
\onecolumngrid

\setcounter{secnumdepth}{3}
\setcounter{section}{0}
\setcounter{equation}{0}
\setcounter{figure}{0}
\renewcommand{\thesection}{S\arabic{section}}
\renewcommand{\theequation}{S\arabic{equation}}
\renewcommand{\thefigure}{S\arabic{figure}}

\section{Coulomb interaction and higher-order gradient terms}
\label{app:corrections}

In this section, we discuss the energy of the skyrmion with its higher-order gradient terms in the presence of Coulomb interaction. If electronic degrees of freedom are gapped out, the energy of a skyrmion can be
written as a functional of the orientation of the
local spin polarization $\vec{n}(\mathbf{r})$ with $|\vec{n}|=1$. In the limit of small doping, long wavelengths contribution of the textures are
expected to dominate the energetics and the leading contributions are given by
Eq.~(\ref{eq:e}). They are scale invariant in two dimensions: for a
size of skyrmion texture $R$ (measured  in units of the lattice constant $a_m$ of the  moir\`e unit cell), neither the contribution from the spin stiffness $\rho_s$ nor from the topological magnetization $\mathcal{M}_T$
depends on $R$. As discussed in the main text, for a given winding number $W$, the first term of Eq.~(\ref{eq:e}) is optimized by the Belavin-Polyakov skyrmion solution~\cite{BelavinPolyakov1975} with energy $4 \pi \rho_s|W|$.
However, for a periodic skyrmion lattice with period $N$, each skyrmion is affected by periodic boundary conditions which are {\em not} optimized by the Belavin-Polyakov solution for a lattice with one skyrmion per magnetic unit cell. For this case, scale invariance of $\rho_s$ suggests that there is an extra energy cost as the order of
\begin{align}\label{deltaEscale}
    \delta E \sim \rho_s \frac{R^2}{N^2},
\end{align}
resulting in a force which shrinks the skyrmion. This term is absent for the tetarton lattice introduced in Ref.~\cite{Bomerich2020} with winding number $W=\pm 2$ per unit cell.

As topological textures carry electric charge in our system, Coulomb interactions affect directly the energetics of skyrmions.
For convenience, let us introduce the topological charge density $\rho(\vec{r})$ carried by the texture
\begin{equation}
\rho(\mathbf{r}) = \frac{1}{4\pi}\,
  \vec{n}\cdot(\partial_x\vec{n}\times\partial_y\vec{n}),
\qquad \int d^2\vec{r}\,\rho(\vec{r}) = W .
\end{equation}
As $C \rho$ is the electric charge density ($-C \rho$ therefore corresponds to an electron density in our convention) with Chern number $C$,
 the energy of the skyrmion in the presence of Coulomb interactions can be approximated as
\begin{equation}
E \approx \int d^2\vec{r} \left[\frac{\rho_s}{2}(\nabla\vec{n})^2
  - \mathcal{M}_T \,\rho(\mathbf{r})\right]
  + \frac{C^2}{2}\!\iint\! d^2\vec{r}\, d^2\vec{r}'\,
    \rho(\mathbf{r})\,V(\mathbf{r}-\mathbf{r}')\,\rho(\mathbf{r}')
  + \dots,
\end{equation}
where $V(\vec{r}-\vec{r}')=\frac{e^2}{4\pi\epsilon_0\epsilon_r}\frac{1}{|\vec{r}-\vec{r}'|}$ is the (unscreened) Coulomb potential if the impact of gates can be neglected; otherwise $V(\vec{r})$ should be replaced by the gate-screened Coulomb potential; see below. The topological magnetization $\mathcal{M}_T$ thus enters as an energy per unit of $\rho$.
In particular, adding $C\delta\mu \!\int\!d^2\vec{r}\,\rho(\vec{r})=C\delta\mu W$ to the grand potential  (as $-C \rho$ corresponds to the electron density) reproduces the replacement $\mathcal{M}_T \to \mathcal{M}_T - C\delta \mu$ used in the main text.

For an isolated texture, the Coulomb energy scales as
$(Ce)^2/(4\pi\epsilon_0\epsilon_r a_m R) \propto 1/R$, assuming that $R$ is small compared to the screening length $d$.
For a double-gate screened Coulomb potential
$V_{\vec{q}}$ [see Eq.~\eqref{eq:Vqapp}], one has
$V_{\vec{q}\to0} = V_0 = e^2 d/(2\epsilon_0\epsilon_r)$, and for $R \gg d$, the effective Coulomb interaction $V_C$ can be approximated as
\begin{align}
V_C \approx \frac{C^2 V_0}{2}\!\int\! d^2\vec{r}\,
   \rho^2(\mathbf{r}) .
    \end{align}
Thus, corrections to the energy scale with $V_0/(a_m R)^2$ for $a_m R\gg d$.
In the End Matter, we showed that minimizing the contribution from $\rho_s$, Eq.~\eqref{deltaEscale}, together with the contribution from the screened Coulomb interaction gives rise to a correction scaling with $\sqrt{V_0 \rho_s}/{N}$.

Besides the Coulomb interaction, there are further corrections to the energy of magnetic textures arising from higher-order gradient terms of $\vec{n}$.
Here, $p$-th order gradient term of $\vec{n}$ $(p>2)$ scale as $\sim R^{2-p}$, and thus become less important for large and smooth topological textures.
The form of such higher gradient terms is constrained by the symmetries of the system.
By defining $\partial \equiv \partial_x + i \partial_y$ and
$\bar{\partial} \equiv \partial_x - i \partial_y$, a contribution built from
$k$-th derivative with respect to $\partial$ and $l$-th derivative with respect to $\bar{\partial}$ of $\vec{n}$ carries the
angular harmonic $m = k-l$. Note that the presence of a  $C_{rz}$ rotation symmetry requires
$m \equiv 0 \ (\text{mod} \ {r})$.
Since TMBG has a
$C_{3z}$ symmetry, $m=3$ is allowed. However, up to the second order of gradient, only
$m=0$ is possible and both the stiffness $\rho_s$ and $\mathcal M_T$ are rotationally invariant. The
leading anisotropy arises at third order,
\clearpage
\begin{align}
E_3 &= \int d^2\vec{r}\; {\rm Re}\!\left[\lambda\,
  \vec{n}\cdot\big(\partial\vec{n} \times \partial^2\vec{n}\big)\right] \nonumber\\
&= \int d^2\vec{r} \Big\{
  \lambda_1\, \vec{n}\cdot\big[\partial_x\vec{n} \times
     (\partial_x^2 - 3\partial_y^2)\vec{n}\big]
+ \lambda_2\, \vec{n}\cdot\big[\partial_y\vec{n} \times
     (3\partial_x^2 - \partial_y^2)\vec{n}\big] \Big\},
\end{align}
with $\lambda_1=\text{Re}[\lambda], \ \lambda_2=\text{Im}[\lambda]$. Note that, one can use a simple rotation of the coordinate system to obtain a real-valued $\lambda=\lambda_1$ with  $\lambda_2=0$. This case is analyzed in the End Matter, see Eq.~\eqref{Eq. anisotropy}.

Now, we see that $E_3$ nominally scales with
 $1/R$. As $E_3$ vanishes for a $C_{3z}$ rotation invariant system, it will contribute from the second order perturbation theory, resulting in a correction to the energy scaling as $\sim \lambda^2/(\rho_s R^2)$.
Note that $E_3$ is odd under $\vec{n}\to-\vec{n}$:
like $\mathcal{M}_T$ itself, it arises only because of the
breaking of time-reversal symmetry by the valley order. The only possible three derivatives term which is even under time reversal is
$\partial\vec{n}\cdot\partial^2\vec{n} =
\tfrac{1}{2}\partial(\partial\vec{n}\cdot\partial\vec{n})$, which has the form of a total
derivative and therefore does not contribute to the skyrmion energy. In fourth order, $m=2$ and $m=4$ are
forbidden as well, so that all quartic terms -- among them
$(\nabla^2\vec{n})^2$, $[(\nabla\vec{n})^2]^2$, $(\nabla\vec{n})^2 \rho$, and
$\rho^2(\vec{r})$ -- are isotropic. From these terms, only the correction due to
$(\nabla \vec n)^2 \rho$ is odd under a transformation $y \to -y$, which maps $\rho \to -\rho$ and thus $W \to -W$.
Therefore this is the only term providing a subleading $1/R^2$ correction to our estimate of $\mathcal M_T$.

In the limit of small doping $\delta \nu$, the size of the magnetic unit cell of our topological textures is set by
\begin{align}
\frac{C W}{N^2}=\delta \nu.
\end{align}
Thus, corrections to the asymptotic energy of topological textures, Eq.~\eqref{skyrenerg}, are expected to vanish in the limit of small doping.

\section{Single-particle Hamiltonian of TMBG} \label{SPTMBG}
In this section, we review the single-particle Hamiltonian of TMBG, based on Ref.~\cite{park2023network, park2026tuning,song2026emerging}. We consider a setup in which monolayer graphene is placed on top of AB-stacked bilayer graphene, with relative twist angle $\theta$. We also apply a perpendicular displacement field to TMBG, which induces the potentials $-U,0,U$ in the three graphene sheets (top to bottom). To study the low-energy physics of TMBG for momentum $\vec{k},\vec{k}'$ in moir\'e Brillouin zone (mBZ), we consider the continuum model
\begin{align}\begin{split}
&H^{\tau}_{\vec{k},\vec{k}'} =
\begin{pmatrix} H^{\tau}_{\textrm{MG}}(\vec{k}_{-\theta/2})\delta_{\vec{k},\vec{k}'} & [T^{\tau}]_{\vec{k},\vec{k}'} \\
           [T^{\tau \dagger}]_{\vec{k},\vec{k}'} &H^{\tau}_{\textrm{BG}}(\vec{k}_{\theta/2})\delta_{\vec{k}',\vec{k}}
             \end{pmatrix} ,
\end{split}\label{eq:Ham}\end{align}
with $\tau = \pm 1$ for valley $K$ and $K'$, respectively. Note that, since we do not consider SOC, all bands of the Hamiltonian in \equref{eq:Ham} are two-fold spin degenerate. Here, we use the rotated momenta $\vec{k}_{\theta} = R(\theta)\vec{k}$, where $R(\theta)$ is the counterclockwise rotation matrix through angle $\theta$. The single-particle Hamiltonian of monolayer and bilayer graphene near the $K$ $(\tau=1)$ or $K'$ $(\tau = -1)$ point can be written as $H^{\tau}_{\textrm{MG}}(\vec{k}) =v\vec{k}\cdot \sigma^{\tau} -U\sigma_0$ with $\sigma^{\tau} = (\tau\sigma_x, \sigma_y)$ and
\begin{align}
H^{\tau}_{\textrm{BG}}(\vec{k})= \left (
\begin{array}{cccc} 0 & v \pi^{\tau^*} & -v_4 \pi^{\tau^*} &  -v_3 \pi^{\tau}\\
             v \pi^{\tau} &0 & \gamma_1 & -v_4 \pi^{\tau*} \\
              -v_4 \pi^{\tau} & \gamma_1
             & U  & v \pi^{\tau*} \\
              -v_3 \pi^{\tau*} &  -v_4 \pi^{\tau}&  v \pi^{\tau}& U
             \end{array} \right)
             \nonumber
\end{align}
with $\pi^{\tau} = \tau k_x-i k_y$, respectively. Here, $\sigma_i$ with $i\in\{0,x,y,z\}$ are the Pauli matrices in sublattice space. In addition, $T^{\tau}$ in Eq.~(\ref{eq:Ham}) describes the tunneling between the monolayer graphene and the upper layer of the bilayer graphene, which is written in momentum space as
$[T^{\tau}]_{\vec{k}',\vec{k}} = \sum_{j=1}^3 T^{\tau}_j\delta_{\vec{k}',\vec{k}-\vec{q}_j}$, with
\begin{align}
T^{\tau}_j =\begin{pmatrix}
w_{AA} & w_{AB}e^{-i\tau(j-1)\frac{2\pi}{3}}  & 0 & 0 \\
w_{AB}e^{i\tau(j-1)\frac{2\pi}{3}} &  w_{AA} & 0 & 0 \\
  \end{pmatrix}.\nonumber
\end{align}
Here, $T^{\tau}_j$ is chosen so that only the upper layer of bilayer graphene, which is adjacent to the monolayer graphene, feels the moir\'e potential. In addition, $\vec{q}_1 = K_{\theta}(0,-1), \ \vec{q}_2 = K_{\theta}(\frac{\sqrt{3}}{2},\frac{1}{2}), \ \vec{q}_3 = K_{\theta}(-\frac{\sqrt{3}}{2},\frac{1}{2})$ are the three momenta corresponding to the dominant interlayer tunneling processes, where $K_{\theta} = 8\pi \ \textrm{sin}(\theta/2)/{3a_0}$ and $a_0=2.46\,\text{\AA}$ is a graphene lattice constant. Following Ref.\ \cite{park2026tuning}, we use the parameters $ v = 8.47 \times 10^5 \ \textrm{m/s}, \ v_3 = 9.19 \times 10^4 \ \textrm{m/s}, \ v_4 = 4.48 \times 10^4 \ \textrm{m/s}, \ \gamma_1 = 361 \ \textrm{meV}, \ w_{AA} = 80 \ \textrm{meV} \ \textrm{and} \ w_{AB} = 110 \ \textrm{meV}$.

\section{Extracting the spin stiffness }\label{app:stiffness}

In this section, we detail the procedure for extracting the spin stiffness $\rho_s$  from the continuum model of TMBG. In the main text, we discussed the implementation of a helical spin texture by applying an external Zeeman field $\vec{B}(\vec{r}) = -B_0\vec{n}_h(\vec{r})$, with $\vec{n}_h(\vec{r})=(\text{cos}[\vec{G}_B\cdot\vec{r}],\text{sin}[\vec{G}_B\cdot\vec{r}],0)$. Performing a unitary transformation to a Hamiltonian which has $SU(2)$ spin-rotation symmetry, it maps $\vec{B}(\vec{r})$ onto the uniform field $\vec{B}'=(-B_0,0,0)$ and shifts the electron momenta according to $\vec{k}\rightarrow \vec{k}-\frac{\vec{G}_B}{2}s_z$ i.e., by $-\vec G_B/2$ for spin-up and
$+\vec G_B/2$ for spin-down electrons.

Now, to include the Zeeman term to the single-particle Hamiltonian of TMBG for valley $\tau=K$ (opposite valley $\tau=K'$ is related by time-reversal), we add the following Hamiltonian
\begin{align}
H^{Z}_{\vec{k},\vec{k}'}= - B_0s_+ \sigma_0 l_0\delta_{\vec{k},\vec{k}'+\vec{G}_B}- B_0s_- \sigma_0 l_0\delta_{\vec{k},\vec{k}'-\vec{G}_B},
\end{align}
to Eq.~\eqref{eq:Ham}, where $s_\alpha, \sigma_\alpha,l_\alpha$ with $\alpha\in\{0,x,y,z\}$ are Pauli matrices in spin, sublattice and layer space, respectively, and $s_{\pm}\equiv(s_x\pm is_y)/{2}$. Then, the single-particle Hamiltonian of TMBG in a presence of Zeeman field can be written as
\begin{align}
H_{\vec{k},\vec{k}'}^B = H^{\tau=K}_{\vec{k}-\frac{\vec{G}_B}{2}s_z,\vec{k}'-\frac{\vec{G}_B}{2}s_z}+H^Z_{\vec{k}-\frac{\vec{G}_B}{2}s_z,\vec{k}'+\frac{\vec{G}_B}{2}s_z}+H^Z_{\vec{k}+\frac{\vec{G}_B}{2}s_z,\vec{k}'-\frac{\vec{G}_B}{2}s_z} \label{Magsing}
\end{align}
\begin{figure*}[t]
	\centering
	\includegraphics[width= \linewidth]{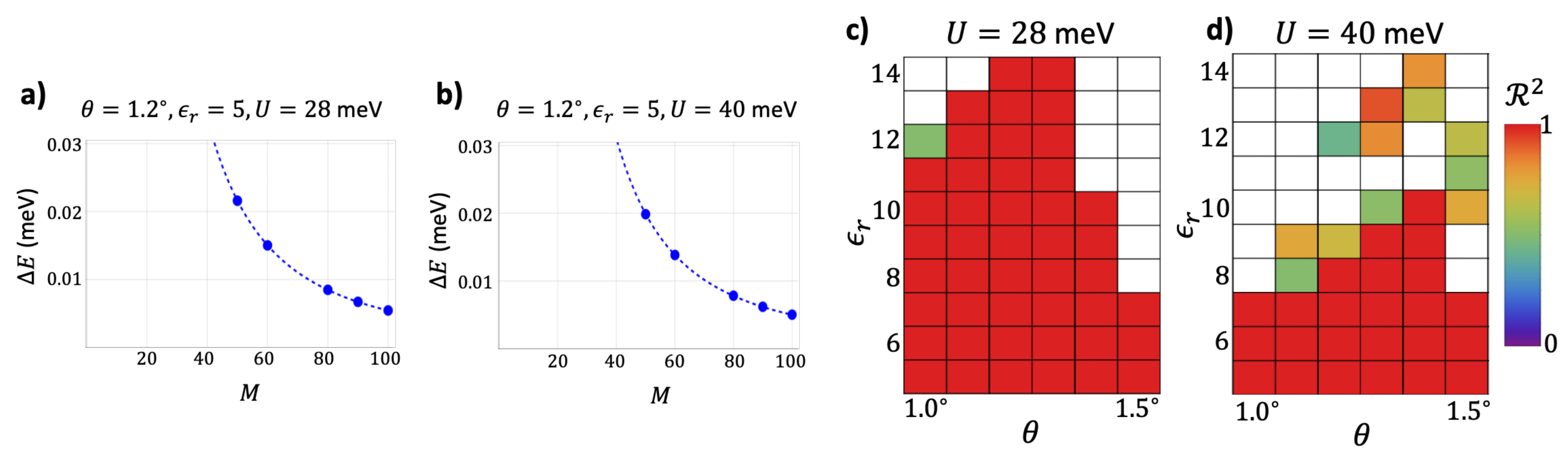}
	\caption{{\bf Spin stiffness and determination coefficient}
\justifying (\textbf{a}-\textbf{b}) HF energy $\Delta E(M)$ of TMBG for five values of $M$ with \textbf{(a)} $U=28 \ \textrm{meV}$ \textbf{(b)} $U=40 \ \textrm{meV}$; see Sec.~\ref{app:stiffness}. We used $(\theta,\epsilon_r)=(1.2^{\circ},5)$. The blue dashed line shows the numerically fitted function from Eq.~\eqref{eq:stiffness_scaling}, which gives $8\pi\rho_s\simeq60 \ \text{meV}$ and $8\pi\rho_s\simeq55 \ \text{meV}$ for (\textbf{a}) and (\textbf{b}), respectively. (\textbf{c}-\textbf{d}) Determination coefficient $\mathcal R^2$ [see Eq.~\eqref{Coeff}] with respect to $(\theta,\epsilon_r)$ for (\textbf{c}) $U=28 \ \text{meV}$, (\textbf{d}) $U=40 \ \text{meV}$. We discard the data for the parameter regime marked with the color white, where either a phase is gapless or $\mathcal R^2<0$. The system size is $12\times 12$.
\label{stiffness}}
\end{figure*} 
Then, we perform a translational invariant self-consistent HF calculation, but using Eq.~\eqref{Magsing} as a single-particle Hamiltonian. For a small $B_0$ and $\vec{G}_B=\vec{G}_0/M$, let us define $E(M)$ as the energy of the HF ground state. We calculate spin stiffness $\rho_s$ by extracting the coefficient of HF energy difference per moir\'e unit cell; $\Delta E(M) \equiv E(M)-E(M=\infty)$ for large $M$ from Eq.~\eqref{eq:stiffness_scaling}. We used $B\simeq0.1 \ \textrm{meV}$, chose five values of $M$ and extracted the spin stiffness $\rho_s$. Note that $M=\infty$ corresponds to a constant magnetic field $B(\vec{r})=(-B_0,0,0)$.

To assess how well the numerical data of $\Delta E(M)$
follow the predicted $1/M^2$ dependence in
Eq.~\eqref{eq:stiffness_scaling}, we evaluate the
quality of the least-squares fit using
\begin{align}
\mathcal R^2=1-
\frac{
\sum_{M\in S}
\left(\Delta E(M)-
\frac{A_M\rho_s|\vec G_0|^2}{2M^2}\right)^2
}{
\sum_{M\in S}
\left(\Delta E(M)-\overline{\Delta E}\right)^2
},
\label{Coeff}
\end{align}
where $\overline{\Delta E}=\frac{1}{5}
\sum_{M\in S}\Delta E(M)$ and we call $\mathcal R^2$  determination coefficient.
Values of $\mathcal R^2$ close to 1 indicate good agreement
between the numerical data and the fitted expression.

Figure \ref{stiffness}(a,b) show $\Delta E(M)$ as a function of $M$ for $(\theta,\epsilon_r)=(1.2^{\circ},5)$ with different interlayer potential differences $U=28,40 \ \text{meV}$. The dashed line shows the numerically fitted function of $\Delta(M)$ from Eq.~\eqref{eq:stiffness_scaling}. We clearly see that our numerical data of $\Delta E(M)$ follows the behavior of Eq.~\eqref{eq:stiffness_scaling} well. For Fig.~\ref{stiffness}(a,b), we extracted the stiffness $8\pi \rho_s \simeq 60 \ \text{meV}$ and $8\pi \rho_s \simeq 55 \ \text{meV}$, respectively. In addition, Fig.~\ref{stiffness}(c,d) show the  coefficient $\mathcal R^2$ as function of $(\theta,\epsilon_r)$ for different $U=28 \ \text{meV}$ and $U=40 \ \text{meV}$. As expected, the fit works best in regimes where the HF band-gap is large; see Fig.~\ref{FigSPTMBG}(d,e) of the main text. This is also the only regime where stable topological textures can be stabilized. Indeed, for all parameters where we predict the emergence of topological textures, the fits work with very high precision with $\mathcal R^2\gtrsim 0.999$. Thus, in the regime relevant for our paper, we can safely ignore all fitting and related finite-size errors for $\rho_s$.

\section{Unrestricted HF calculation}\label{app:HF}
In this section, we detail the procedure of the unrestricted Hartree-Fock (UHF) calculation. Since we are interested in a spin-valley ferromagnet, we will consider a single valley $K$ only and two spins $s\in\{\uparrow,\downarrow\}$ for the calculation. We begin with the single-particle dispersion
\begin{align}
H_{\text{BM}} = \sum_{\vec{k}\in\text{mBZ}}E_{\vec{k},\alpha}c^{\dagger}_{\vec{k},\alpha}c_{\vec{k},\alpha}\label{singleparticle}.
\end{align}
Here, $E_{\vec{k},\alpha}$ is the single-particle dispersion with $\alpha = (n,s,\tau=K)$ as (band, spin, valley) index and $c^{\dagger}_{\vec{k},\alpha}$ is the band creation operator for band index $n$.

Now, we consider the normal ordered density-density Coulomb interaction
\begin{align}
H_V = \frac{1}{2A}\sum_{\vec{q}\in\mathbbm{R}^2}V_{\vec{q}} :\hat\rho_{\vec{q}}\hat\rho_{-\vec{q}}:=\frac{1}{2A}\sum_{\vec{q}\in\mathbbm{R}^2} \sum_{\vec{k},\vec{k'}\in \textrm{mBZ}}V_{\vec{q}}[\Lambda_{-\vec{q}}(\vec{k})]_{\alpha \delta}[\Lambda_q(\vec{k}')]_{\beta \gamma}c^{\dagger}_{\vec{k},\alpha}c^{\dagger}_{\vec{k}',\beta}c_{\vec{k}'+\vec{q}, \gamma}c_{\vec{k}-\vec{q} ,\delta} \label{Interaction}.
\end{align}
Here, $::$ denotes normal ordering, $A$ is the total system size, $[\Lambda_{\vec{q}}(\vec{k})]_{\alpha,\beta} =\braket{u_{\vec{k},\alpha}|u_{\vec{k}+\vec{q},\beta}}$ is the form factor and $\hat\rho_{\vec{q}} = \sum\limits_{\vec{k}\in\text{mBZ}} c^{\dagger}_{\vec{k}}\Lambda_{\vec{q}}(\vec{k})c_{\vec{k}+\vec{q}}$ is the density operator. We use the double-gate Coulomb interaction
\begin{align}
V_{\vec{q}} = \frac{e^2}{2\epsilon_0\epsilon_r |\vec{q}|}\text{tanh}(|\vec{q}|d),\label{eq:Vqapp}
\end{align}
where $e$ is the electron charge, $\epsilon_0$ is the vacuum permittivity, $\epsilon_r$ is the relative permittivity and $d$ is the screening length. Performing a mean-field decoupling of Eq.~\eqref{Interaction} with a correlator $[P_{\vec{k},\vec{k}'}]_{\alpha,\beta}\equiv \braket{c^{\dagger}_{\vec{k},\alpha}c_{\vec{k}',\beta}}$, we obtain the Hartree $H_{\text{Hartree}}[\mathbf{P}]$ and Fock Hamiltonian $H_{\text{Fock}}[\mathbf{P}]$ as
\begin{align}
H_\text{Hartree}[\mathbf{P}] = \sum\limits_{\vec{q}\in\mathbbm{R}^2}\sum\limits_{\vec{k}\in \text{mBZ}} c^{\dagger}_{\vec{k}}h_{\text{Hartree}}[\vec{k},\vec{q},\mathbf{P}]c_{\vec{k}+\vec{q}},\ \  H_\text{Fock}[\mathbf{P}] = \sum\limits_{\vec{q}\in\mathbbm{R}^2}\sum\limits_{\vec{k},\vec{k}'\in \text{mBZ}} c^{\dagger}_{\vec{k}}h_{\text{Fock}}[\vec{k},\vec{k}',\vec{q},\mathbf{P}]c_{\vec{k}'-\vec{q}},
\end{align}
where
\begin{subequations}
\begin{align}
\begin{split}
h_{\text{Hartree}}[\vec{k},\vec{q},\mathbf{P}] = \frac{1}{A}V_{\vec{q}}\Lambda_{\vec{q}}(\vec{k})\sum_{\vec{k}'\in\text{mBZ}}\text{tr}[(P_{\vec{k}',\vec{k}'-\vec{q}}-\tilde{P}_{\vec{k}',\vec{k}'-\vec{q}})\Lambda^T_{-\vec{q}}(\vec{k}')]
\end{split}\\
\begin{split}
h_{\text{Fock}}[\vec{k},\vec{k}',\vec{q},\mathbf{P}] = -\frac{1}{A}V_{\vec{q}}\Lambda_{\vec{q}}(\vec{k})[P_{\vec{k}',\vec{k}+\vec{q}}-\tilde{P}_{\vec{k}',\vec{k}+\vec{q}}]^T\Lambda_{-\vec{q}}(\vec{k}'),
\end{split}
\end{align}
\end{subequations}
and $\mathbf{P}$ is the combined correlator of $P_{\vec{k},\vec{k}'}$ written in combined spinor space $\mathbf{c} \equiv (c_{\vec{k}_1} \ c_{\vec{k}_2}\cdots \  c_{\vec{k}_j} \cdots)^T$ with $\vec{k}_j\in\text{mBZ}$. Here, we used the periodic gauge $c^{\dagger}_{\vec{k}+\vec{G}} = c^{\dagger}_{\vec{k}}$ with $\vec{k}\in\text{mBZ}$ and moir\'e reciprocal vector $\vec{G}$, which gives $\Lambda_{\vec{q}}(\vec{k}+\vec{G})=\Lambda_{\vec{q}}(\vec{k})$ for general $\vec{q}\in\mathbbm{R}^2$ and $\vec{k}\in\text{mBZ}$. Note that imposing the constraint $P_{\vec{k},\vec{k}'}\propto\delta_{\vec{k},\vec{k}'}$ exactly recovers the translationally invariant HF solution. In addition, $\tilde{P}$ (and $\tilde{\mathbf{P}}$ as the combined version) is the reference correlator matrix. This term is included to prevent double-counting interaction effect, since we use the parameters obtained from density functional theory. In our work, we use the ``average'' scheme as $\tilde{\mathbf{P}}=\mathbbm{I}/2$ for the active bands, $\tilde{\mathbf{P}}=\mathbbm{I}$ for the occupied remote bands and $\tilde{\mathbf{P}}=0$ for the unoccupied remote bands.

Now, by additionally expressing $H_{\text{BM}} = \mathbf{c}^{\dagger}\mathbf{h}_{\text{BM}}\mathbf{c}$, $H_{\text{Hartree (Fock)}} = \mathbf{c}^{\dagger}\mathbf{h}_{\text{Hartree (Fock)}}[\mathbf{P}]\mathbf{c}$ in $\mathbf{c}$-spinor basis, the energy $E(\mathbf{P})$ can be computed as
\begin{align}
E(\mathbf{P}) = \text{tr}[\mathbf{P}^T(\mathbf{h}_{\text{BM}}+\mathbf{h}_{\text{Hartree}}[\mathbf{P}/2]+\mathbf{h}_{\text{Fock}}[\mathbf{P}/2])]\label{UHFener}.
\end{align}

\section{Skyrmion and antiskyrmion ansätze} \label{ansatz}
In this section, we discuss the skyrmion and antiskyrmion ansätze in detail, which are used for the initial ansatz for the UHF calculation. For the $N\times N$ momentum mesh spanned with two reciprocal vectors $\vec{G}_1 = K_{\theta}(\sqrt{3},0), \ \vec{G}_2=K_{\theta}\left(-\frac{\sqrt{3}}{2},\frac{3}{2}\right)$, we define three vectors $\vec{Q}_1\equiv \vec{G}_1/N$, $\vec{Q}_2\equiv \vec{G}_2/N$, $\vec{Q}_3$ = $-\vec{Q}_1-\vec{Q}_2$ and $\vec{e}_{j}\equiv \vec{k}_z\times\frac{\vec{Q}_j} {|\vec{Q}_j|}$, where $\vec{k}_z= (0,0,1)$ is a unit vector in spin space. Then, we write the Fourier mode of the three component spin vector $\vec{n}^{\eta=+}(\vec{q})$ for the skyrmion as
\begin{align}
\vec{n}^{\eta=+}(\vec{q})=\sum_{j=1}^3\frac{m_1}{2}\left[e^{i\varphi_j}(\vec{k}_z-i \vec{e}_j)\delta_{\vec{q},\vec{Q}_j}+e^{-i\varphi_j}(\vec{k}_z+i \vec{e}_j)\delta_{\vec{q},-\vec{Q}_j}\right],
\end{align}
where $m_1$ determines the strength of the in-plane spin modulation and $\varphi_j $ with $j\in\{1,2,3\}$ is the relative phase. In addition, to construct the Fourier mode of the antiskyrmion $\vec{n}^{\eta=-}(\vec{q})$, we used the spatially reflected texture as $\vec{n}^{\eta=-}(\vec{q}) = \vec{n}^{\eta=+}(q_x,-q_y)$, where $\vec{q}=(q_x,q_y)$. In this work, we choose $m_1 = 1, \varphi_j=0$.

Now, we consider the Hamiltonian
\begin{align}
H^{\eta}=\sum_{\vec{k}\in\text{mBZ}}\sum_{\vec{q}\in\mathbbm{R}^2}c^{\dagger}_{\vec{k}}[\vec{n}^{\eta}(\vec{q})\cdot \vec{s}]c_{\vec{k}+\vec{q}}
\end{align}
with $\vec{s}=(s_x,s_y,s_z)$. Then, we construct a correlator $\mathbf{P}_{\pm,N}$ by filling the states with the lowest $N^2\mp C$ energy for the given filling $\nu = 1\mp C/N^2$. Then, using $\mathbf{P}_{\pm,N}$ as the initial ansätze, we perform the UHF calculation with $n$ iterations and use the updated correlator $\mathbf{P}^{[n]}_{\pm,N}$ as our skyrmion and antiskyrmion ansatz with their energies $E^{[n]}_{\pm}(N)=E(\mathbf{P}^{[n]}_{\pm,N})\mp \frac{C}{2}\Delta_{\text{HF}}$ from Eq.~\eqref{UHFener} (note that we set the chemical potential in the middle of the HF band-gap), which are used for Eq.~\eqref{totalskyr} in the main text. 

\section{Real-space spin texture of moir\'e system}\label{app:texture}
In this section, we detail the numerical procedure to check that our skyrmion/antiskyrmion ansatz constructed from Sec.~\ref{ansatz} has a well quantized winding number $W=\pm1$. For a given moir\'e reciprocal vector $\vec{G}$, we first define $u_{\vec{G},b,s,\tau=K,\beta,l}(\vec{k})$ as the $\vec{G}$ component of the BM wavefunction with band index $b$, spin index $s$, valley index $\tau=K$, sublattice index $\beta$ and layer index $l$ indices. Then, the real space spin configuration $S_{a}(\vec{r})$ of skyrmion/antiskyrmion correlator $\mathbf{P}_{\pm,N}$ for given spin component $a\in\{x,y,z\}$ can be written as \cite{park2026tuning}
\begin{align}
S_{a}(\vec{r}) = \frac{1}{N^2}\sum_{\beta}\sum_{l}\sum_{s,s'}\sum_{\vec{k},\vec{k}'\in\text{mBZ}}\sum_{\vec{G},\vec{G}'}\braket{c^{\dagger}_{\vec{k},b,s,K}c_{\vec{k}',b,s',K}}u^*_{\vec{G},b,s,K,\beta,l}(\vec{k})[s_a]_{s,s'}u_{\vec{G}',b,s',K,\beta,l}(\vec{k}')e^{-i(\vec{k}-\vec{k}'+\vec{G}-\vec{G}')\cdot\vec{r}}.\label{Spinexp}
\end{align}
Note that the HF unit cell is enlarged by a factor of $N\times N$. Let us define $\vec{R}_1 \equiv L_{\theta}\left(\frac{\sqrt{3}}{2},\frac{1}{2}\right),\vec{R}_2\equiv L_{\theta}\left(0,1\right)$ as primitive lattice vectors of the original moir\'e unit cell where $L_{\theta} = a_0/(2 \ \text{sin}[\theta/2])$ and $a_0=2.46\,\text{\AA}$ is a graphene lattice constant. Then, we define the mesh of the enlarged HF unit cell 
\begin{align}
\text{O}_{N}\equiv\left\{\sum_{i=1}^2m_i\vec{R}_i\bigg|0\leq m_i\leq N-1\right\},
\end{align}
and define the compact notation $[m_1,m_2]_{N}\equiv m_1\vec{R}_1+m_2\vec{R}_2$. To compute $W$, we divide the real-space mesh into $2N^2$ number of triangles, where we connect the triple of points in two ways: $\{[m_1,m_2]_{N},  [m_1+1,m_2]_{N}, [m_1,m_2+1]_{N}\}$ and $\{[m_1,m_2]_{N},  [m_1,m_2+1]_{N}, [m_1-1,m_2+1]_{N}\}$ for non-negative integer $0\leq m_1, m_2\leq N-1$ with periodic boundary conditions. Defining $\vec{S}(\vec{r})$ as the normalized spin vector of $[S_{x}(\vec{r}),S_{y}(\vec{r}),S_{z}(\vec{r})]$ such that $|\vec{S}(\vec{r})|=1$, the solid angle subtended by three spin vectors $\Phi_{m_1,m_2;n_1,n_2;o_1,o_2}$ can be written as \cite{Bomerich2020}
\begin{align}
\begin{split}
\Phi_{m_1,m_2;n_1,n_2;o_1,o_2} = 2 \text{arctan}\left[\frac{\vec{S}([m_1,m_2]_N)\cdot [\vec{S}([n_1,n_2]_{N})\times \vec{S}([o_1,o_2]_{N})]}{1+\vec{S}([m_1,m_2]_{N})\cdot \vec{S}([n_1,n_2]_{N})+\vec{S}([n_1,n_2]_{N})\cdot \vec{S}([o_1,o_2]_{N})+\vec{S}([o_1,o_2]_{N})\cdot \vec{S}([m_1,m_2]_{N})}\right]\end{split}\nonumber,
\end{align}
and the corresponding winding number $W$ as
\begin{align}
W = \frac{1}{4\pi}\sum_{0\leq m_1,m_2\leq N-1}[\Phi_{m_1,m_2;m_1+1,m_2;m_1,m_2+1}+\Phi_{m_1,m_2;m_1,m_2+1;m_1-1,m_2+1}]\label{Wind}
\end{align}
Using Eq.~\eqref{Wind}, we numerically checked quantized $W = \pm1$ for skyrmion and antiskyrmion ansatz $\mathbf{P}_{\pm,N}$, respectively.

\section{Orbital magnetization}\label{app:OM}
In this section, we discuss the detailed procedure for calculating orbital magnetization of the ferromagnetic Chern insulator. As we did in Sec.~\ref{app:HF}, we define $E_{\vec{k},b,s}$ and $|u_{\vec{k},b,s}\rangle$ as the valley-resolved spin-degenerate single-particle energy dispersion and wavefunction for the band $b$ and spin $s\in\{\uparrow,\downarrow\}$, respectively. 
Within our system, a single conduction band, denoted by $\textbf{b}$, is filled by spin- and valley-polarized electrons. We denote the dispersion of this band by $E_{\vec{k},\textbf{b},\uparrow}$ and its band maximum by $\text{E}_{\textbf{b}}\equiv\underset{ \ \vec{k}\in\text{mBZ}}{\text{max}}E_{\vec{k},\textbf{b},\uparrow}$. Besides this band, also the valence bands and the filled $K'$ bands contribute to the orbital magnetization, but the contribution from valley $K$ and $K'$ cancel pairwise within our model. Therefore, only the orbital magnetization of the $\textbf{b}$ band survives.

For our calculation, we consider a setup, where a conduction band with spin $s=\uparrow$ is occupied and $s=\downarrow$ is unoccupied, where these two bands are split by interaction. We define this splitting $\Delta_{\vec{k}}$ at momentum $\vec{k}\in\text{mBZ}$, which we obtain from a translational invariant HF calculation. To take this effect into account, we define the effective interaction-induced dispersion $E_{\vec{k},n,s}'$ as
\begin{align}
E^{'}_{\vec{k},n,s}=E_{\vec{k},n,s}-\Delta_{\vec{k}}\Theta(\text{E}_{\mathbf{b}}-E_{\vec{k},n,s})\delta_{s,\uparrow},
\end{align}
with a unit step function $\Theta$. In addition, we point out that for the ferromagnetic Chern insulator without any spin mixing, the wavefunction does not change compared to a single-particle wavefunction.

With this setup, the orbital magnetization $M_{\mathbf{b}}$ of the ferromagnetic Chern insulator \cite{zhu2020voltage} can be written as $M_{\mathbf{b}}=M_{\mathbf{b}}^1-Ce\mu/h$, with chemical potential $\mu$, $\partial_{i}H\equiv \frac{\partial H}{\partial \vec{k}_{i}} \ (i\in \{x,y\})$ and
\begin{align}
M^1_{\mathbf{b}}=\frac{e}{\hbar}\textrm{Im}\int_{\text{mBZ}}\frac{d^2\vec{k}}{(2\pi)^2}\sum_{b'\neq \mathbf{b}}\frac{\langle u_{\vec{k},\mathbf{b},\uparrow}|\partial_{x}H|u_{\vec{k},b',\uparrow} \rangle \langle u_{\vec{k},b',\uparrow}|\partial_{y}H|u_{\vec{k},\mathbf{b},\uparrow} \rangle}{(E^{'}_{\vec{k},\mathbf{b},\uparrow}-E^{'}_{\vec{k},b',\uparrow})^2}(E^{'}_{\vec{k},\mathbf{b},\uparrow}+E^{'}_{\vec{k},b',\uparrow}).\label{OM}
\end{align}

\section{Skyrmions energetics in $C=-1$ band}\label{app:Chern1}

\begin{figure*}[t]
	\centering
	\includegraphics[width= \linewidth]{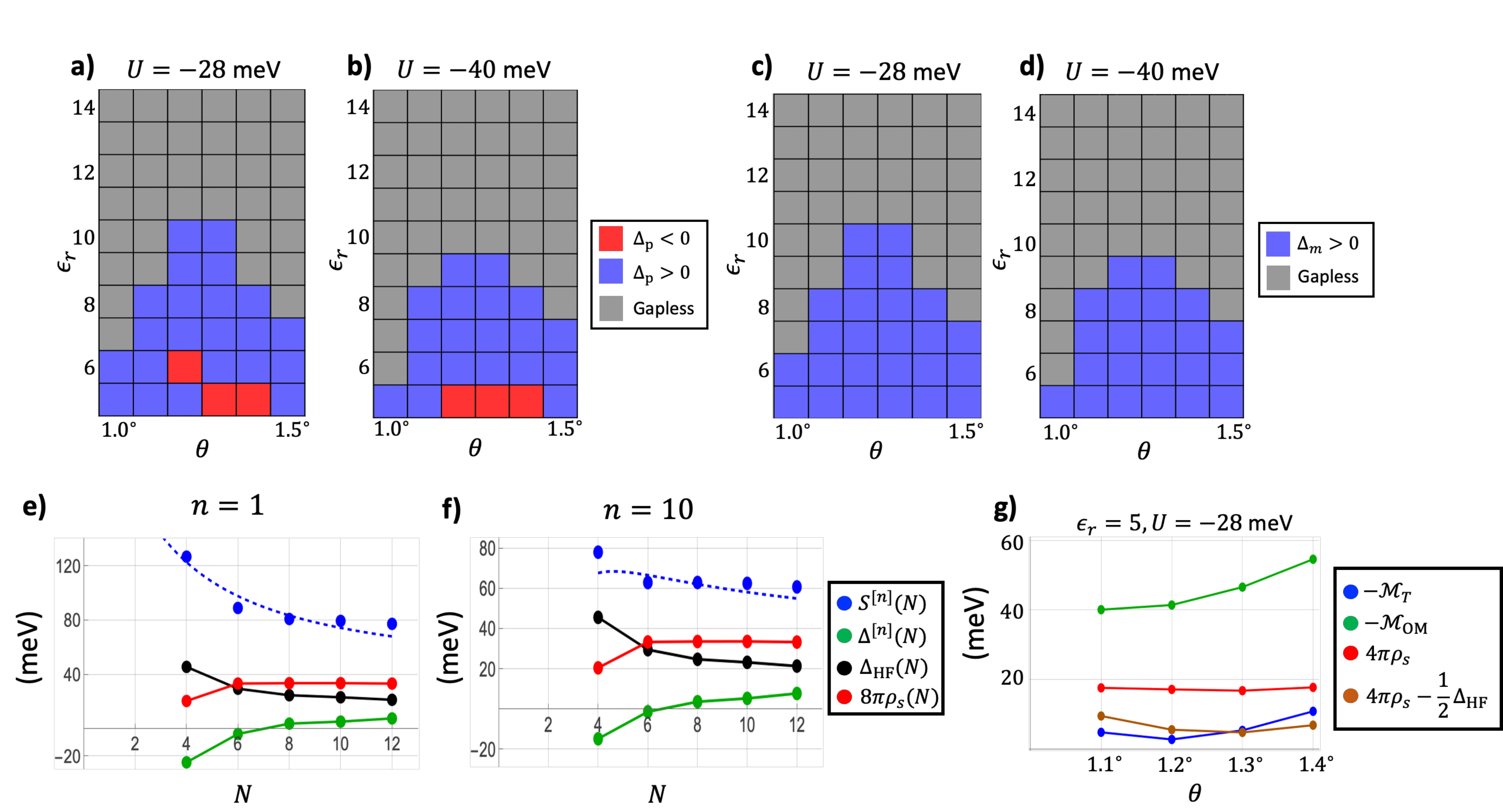}
	\caption{{\bf Phase diagram of TMBG for $C=-1$ band}
\justifying Phase diagram for hole doping with respect to twist angle $\theta$ and relative permittivity $\epsilon_r$ for the interlayer potential differences \textbf{(a)} $U=-28 \ \textrm{meV}$ and \textbf{(b)} $U=-40 \ \textrm{meV}$. (\textbf{c}-\textbf{d}) same as (\textbf{a}-\textbf{b}), but for electron doping. Only for hole doping, we obtain topological magnetic textures, marked by red. (\textbf{e}-\textbf{f}) $S^{[n]}(N)$, $\Delta^{[n]}(N)$, $\Delta_{\text{HF}}(N)$ and $8\pi \rho_s(N)$ as a function of system size $N$ for two different numbers of iterations (\textbf{e}) $n=1$ and (\textbf{f}) $n=10$. $\Delta_{\text{HF}}(N)$ and $8\pi \rho_s(N)$ are extracted from translational invariant HF calculation. We used $(\theta,\epsilon_r,U) = (1.2^{\circ},5,-28 \ \text{meV})$.  (\textbf{g}) Topological magnetization $-\mathcal{M}_T$, $-\mathcal{M}_{\text{OM}}$ from Eq.~\eqref{OMenergy}, $4\pi\rho_s$ and $4\pi\rho_s-\frac{1}{2}\Delta_{\text{HF}}$ with respect to $\theta$ for $(\epsilon_r,U)=(5,  -28\ \text{meV})$. We used $(n,N)=(10,10)$. We point out two things in order: (i) For (\textbf{a,b}), a parameter region, where either $\Delta^{[n]}(N)$ is unstable with respect to system size $N$ or iteration number $n$, is considered as $\Delta_\text{p}>0$ (blue). (ii) In contrast to Fig.\ \ref{Fig:phasedia}, there is no parameter region, where $8\pi \rho_s<|C|\Delta_{\text{HF}} = \Delta_{\text{HF}}$.}\label{supChernm1}
\end{figure*}

In this section, we explore our model for negative $U$, where a $C=-1$ band emerges (assuming a valley-$K$ polarized state). In the main text, we considered instead the case of $U>0$ with a $C=2$ band.
The results of this appendix show that the topological magnetization is equally important in both cases.

We study $U = -28, -40 \ \text{meV}$ and values of $\theta$ ranging from $1.0^{\circ}$ to $1.5^{\circ}$. In analogy to the calculation with the $C=2$ band discussed in the main text, we performed a calculation for single-hole and single-electron doping with the $C=-1$ band from TMBG. Figure \ref{supChernm1} shows the phase diagram and the energetics of the skyrmions for this setup, which can be directly compared to Fig.~\ref{fig:energetics} and Fig.~\ref{Fig:phasedia} in the main text.

Before we highlight some main differences compared to the $C=2$ band, we point out that the parameter region, where a QAH state with $C=-1$ is obtained, is smaller for $U<0$ than for $U>0$. This is because  reversing the direction of the displacement field $(U\rightarrow -U)$ while keeping other parameters identical increases the single-particle bandwidth, and therefore requires a larger interaction strength to induce a QAH state compared to the $C=2$ band.

Now, let us focus on the energetics of skyrmions. First, for the $C=-1$ band ($U<0$), we are always in the regime, where the spin-stiffness is large compared to the HF band-gap,
$4\pi \rho_s > \frac{|C|\Delta_{\text{HF}}}{2} =\frac{\Delta_{\text{HF}}}{2}$. In contrast, for the $C=2$ band and $U>0$, we found substantial parameter regimes with  $4\pi \rho_s<\frac{|C|\Delta_{\text{HF}}}{2}=\Delta_{\text{HF}}$ (see  region marked by crosses in Fig.~\ref{Fig:phasedia}).

Comparing the two cases, the spin stiffness for $(\theta,\epsilon_r,|U|,C)=(1.2^{\circ},5,28 \ \text{meV},-1)$ is smaller by a factor 1.75 compared to $(\theta,\epsilon_r,|U|,C)=(1.2^{\circ},5,28 \ \text{meV},2)$, but this effect is overcompensated by $|C| \Delta_\text{HF}$ being more than a prefactor two larger for $C=2$. Nevertheless, we still find a parameter regime [see red regions in Fig.~\ref{supChernm1}(a,b)] where for hole-doping, topological textures are stabilized. This is only possible as $-\mathcal M_T$ becomes larger than $4 \pi \rho_s-\frac{\Delta_\text{HF}}{2}$, showing the importance of considering the topological magnetization. We also observe larger finite-size effects for $U<0$, probably related to the smaller HF band-gaps.

\end{document}